\documentclass[aps,physrev,longbibliography,reprint,floatfix,groupedaddress,amsmath,amssymb]{revtex4-2}
\usepackage{graphicx}
\begin{document}
\title{Detecting the Arrow of Time in Gaussian Random Fields Near Criticality}
\author{Alexandre L. M. Levada}
\affiliation{Department of Computing, Federal University of S\~ao Carlos, S\~ao Carlos, SP, Brazil}
\begin{abstract}
How many spatial modes of a Gaussian random field must we observe to tell which of two images came first? We consider a stationary scalar field on a two-dimensional lattice with a local asymmetric drift. An observer retains a disk of long wavelengths at a fixed frame interval. We first assume known dynamics. The optimal decision combines signed areas traced by pairs of field amplitudes. At fixed distance from criticality, reaching any fixed accuracy strictly between chance and certainty requires a number of real Fourier coordinates proportional to the square root of the number of sites. In the critical window a bounded number suffices, and any diverging subextensive disk yields vanishing error while capturing a vanishing share of entropy production. When the two independent pairs share an unknown nonzero local drift, one labeled pair calibrates the direction of playback for the other. Pooling signed areas then yields vanishing error under the same spatial scaling as the known-drift classifier. A contrasting nonlocal drive makes even complete movies reversible at resonant frame intervals. These results separate the spatial information needed to recognize the arrow of time from the dissipation that generates it.
\end{abstract}
\maketitle
\section{Introduction}
\label{sec:intro}

Imagine receiving two images of a fluctuating field in random order. The camera can resolve broad patches, but it blurs fine detail. As the field grows, must the camera resolve more and more patterns to tell which image came first? Or can the largest fluctuations alone reveal the arrow of time?

\begin{figure*}[t]
\centering
\includegraphics[width=.93\textwidth]{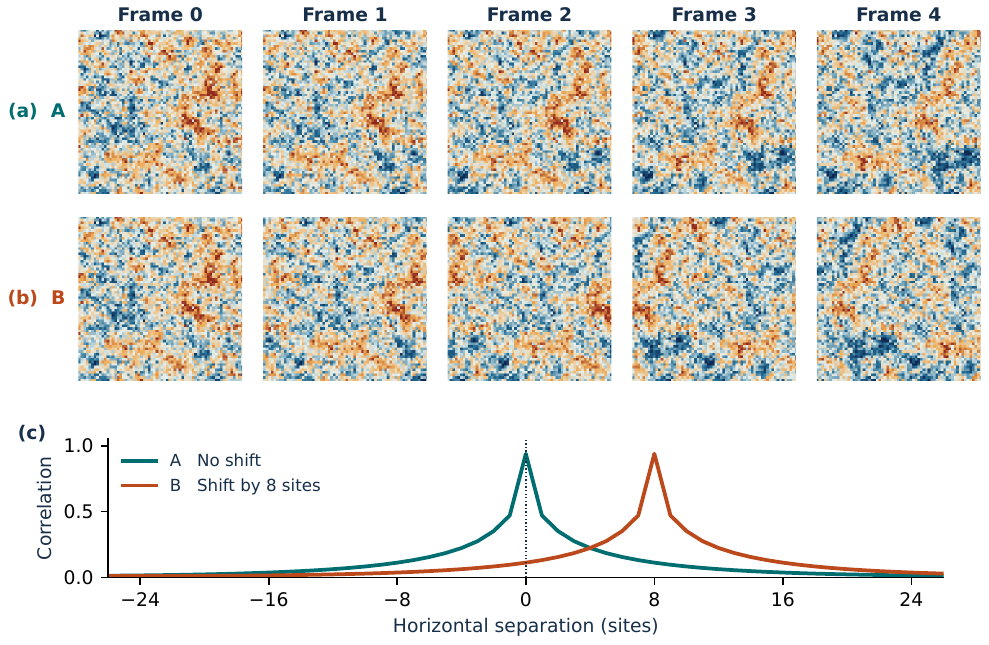}
\caption{\textbf{Two movies, one snapshot distribution.}
(a) A stationary Gaussian field relaxes on a periodic $64\times64$
lattice ($a=0.94$, $b=0.996$). (b) At frame $n$ the same realization is shifted $8n$
sites to the right, wrapping at the edge. Both rows use one color
scale, with blue and orange for negative and positive fluctuations.
Corresponding frames have identical Fourier magnitudes.
(c) The theoretical correlation between a site now and a site
a horizontal distance $d$ away one frame later peaks at $d=0$
in A and $d=8$ in B. Compare frames 0 and 4 alone. A shift of
32 sites to the right is also a shift of 32 sites to the left.
The two directions of playback then have identical laws within
each row, although the rows remain distinguishable from each other.}
\label{fig:movies}
\end{figure*}

Cover all but the first column of Fig.~\ref{fig:movies}.
The two pictures are identical. Now uncover the remaining
columns and follow a patch of color. In the upper row the patch
gradually changes shape. In the lower row it also travels to the
right. If we played both movies backward, how could we tell?

A reader might look for a feature that grows sharper or fades
away. In a stationary movie, however, patches form as often as
they disappear in the long run. Even a perfect inventory of the
shapes present in a single image can miss a persistent direction
of motion. A more revealing question is where to look in the
next frame for a fluctuation seen here and now.

This distinction has a physical counterpart. A stationary
density describes how often the system visits different
configurations. A current describes how probability moves
among them. Measurements of fluctuating filaments, for example,
have revealed broken detailed balance through currents in a
space of shapes~\cite{battle}. In stochastic thermodynamics,
comparing the probabilities of a trajectory and its reverse
gives a quantitative measure of irreversibility
\cite{maes,seifert,dc}. Interpreting this comparison as physical
entropy production requires the appropriate reversal of the
physical variables and local detailed balance. Throughout this
article the field values are even under time reversal, and
playback reverses frame order while keeping the spatial axes fixed.

\subsection*{How many patterns are enough?}

Our camera is an ideal spatial filter. It keeps complete circles of Fourier frequencies up to a cutoff, including their interiors. We count the $M$ real amplitudes retained from each frame of an $N$-site field. Measuring one such amplitude can require access to the entire sample. Our budget therefore counts the numbers delivered to the observer per frame. It makes no claim about the number of physical sensors needed to obtain them.

\begin{figure*}[t]
\centering
\includegraphics[width=.97\textwidth]{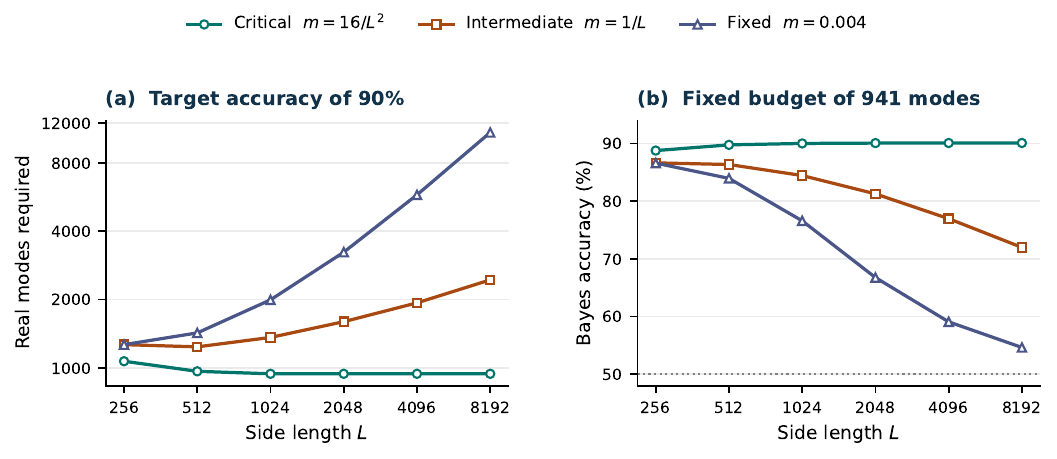}
\caption{\textbf{How criticality changes the cost of reading two images.}
(a) Smallest complete low-frequency disk reaching $90\%$ Bayes accuracy. The vertical scale is logarithmic. (b) Accuracy if the camera always reports 941 real Fourier coordinates per frame. The horizontal axis is logarithmic in both panels. Only the distance $m=1-b$ from the stability boundary changes between curves. The local drive is $\omega=0.03$ and the interval is $h=3$. Points come from numerical integration of the Gaussian decision probabilities. The finite-size curves need not be monotone. The budget is optimal only among nested disks.}
\label{fig:budget}
\end{figure*}

Figure~\ref{fig:budget} previews the main result. For a local drift on an $L\times L$ lattice, $N=L^2$, fix the time between pictures and ask for $90\%$ correct decisions under equal prior odds. At fixed distance from criticality the required budget eventually grows in proportion to $L$. When the correlation length instead grows in proportion to $L$, the same target can be met with a bounded budget. In this regime every sufficiently broad collection of long waves has a chance to reveal motion, even though these waves need not account for much of the dissipation.

We distinguish reaching a fixed target from driving the error all the way to zero. The latter requires a growing budget even in our critical window. The important change is how slowly it may grow.

\subsection*{A movie we can reverse exactly}

Here is a recipe for making the two movies. Let $C$ be a
positive definite translation-invariant spatial covariance and
let $\xi_n$ be independent centered Gaussian images of covariance
$C$. Start independently with $X_0$ drawn from the same law.
For $0<a<1$, generate the upper row by
\begin{equation}
 X_{n+1}=aX_n+\sqrt{1-a^2}\,\xi_{n+1}.
 \label{eq:refresh}
\end{equation}
The first term preserves part of the previous frame. The
second restores exactly the variance lost in the first.
The covariance of two consecutive images is $aC$ in either
order. Since their joint law is Gaussian, exchanging the two
images preserves that law. The Markov property extends this
symmetry to a movie of any length.

Let $P$ shift an image eight sites to the right. For the lower
row set $Y_n=P^nX_n$. Translation invariance gives
$PCP^\top=C$, so each frame still has law $\mathcal N(0,C)$.
We have deliberately coupled the two movies to make the
displacement visible. With independent realizations the
equality of their snapshot laws would still hold.

What changes between frames? For a centered stationary movie
$Z_n$, define $K_m=\mathbb E[Z_{n+m}Z_n^\top]$. In our example,
\begin{equation}
 K_m^{A}=a^m C,\qquad K_m^{B}=a^m P^m C,\quad m\geq 0 .
 \label{eq:lag}
\end{equation}
Reversing playback transposes $K_m$. A positive fluctuation
in B predicts a similar fluctuation eight sites to the right
one frame later. In reverse it predicts one eight sites to the
left. This difference is visible in the displacement of the
peak in Fig.~\ref{fig:movies}(c). Asymmetries of two-time
correlations are established probes of nonequilibrium dynamics
\cite{ohga,gl}.

Now keep frames $0,4,8,\ldots$. Since $P^4=P^{-4}$, every
retained lag has a symmetric covariance. The joint distribution
of any finite collection of Gaussian frames is fixed by its
mean and covariance. The sampled movie is therefore exactly
reversible. Recording more frames at this same interval cannot
recover their direction. An observer can still tell the two
rows apart by their correlations at lag four. Identifying
the movie and identifying its direction are different tasks.

\subsection*{From a moving pattern to a physical current}

The shift is a discrete example of what a camera can miss.
It specifies no unique motion between exposures. To ask how
much entropy a physical system produces during that time, we
will specify continuous Langevin dynamics and compare distinct
currents that preserve a common Gaussian field law~\cite{gl}.
This separates the geometry of the stationary distributions
studied in Gaussian random fields~\cite{lev1,lev2} from the
evidence for time reversal carried by their trajectories.

The same comparison can be posed as a classification problem.
Given a movie with equal prior odds of forward and backward
playback, what is the best decision rule, and which correlations
does it use? Likelihood-based decisions and learned classifiers
have connected this task to dissipation~\cite{feng,decision,seif}.
The Gaussian setting lets us write down the optimal score and
ask how much of it survives imperfect observation. Even when
a score averages to a large positive value, a single short
record may favor the wrong direction.

The physical question is whether a large fluctuation is useful because it is bright, because it persists, or because it moves in a preferred direction. Spectral studies have resolved irreversibility across wavelengths and oscillatory modes~\cite{nardini,seara,sek}. Dissipation near criticality has also been studied in active fields~\cite{cc}. In our setting, critical slowing down can prolong the memory of a pattern~\cite{critical}. We ask how these effects determine a decision from two frames. We first construct a spatially coupled Gaussian field, introduce a local drive and identify the signed areas that enter its optimal decision. We then derive the observation threshold in Sec.~\ref{sec:spectrum}.

A second drive shows where the spatial argument stops. Time-symmetric observations can constrain dissipation hidden by coarse graining~\cite{skin}. Related questions arise in reversible embedding~\cite{jia}, stroboscopic inference~\cite{bauer} and the inference of hidden sources from scalar spectra~\cite{rodgers}. We show how even a full spatial record can lose all directional evidence when the camera clock is synchronized with the motion~\cite{cisneros,yue}.

\section{The anatomy of a Gaussian random field}
\label{sec:anatomy}

\subsection{From random pixels to interacting systems}

\begin{figure*}[t]
\centering
\includegraphics[width=.98\textwidth]{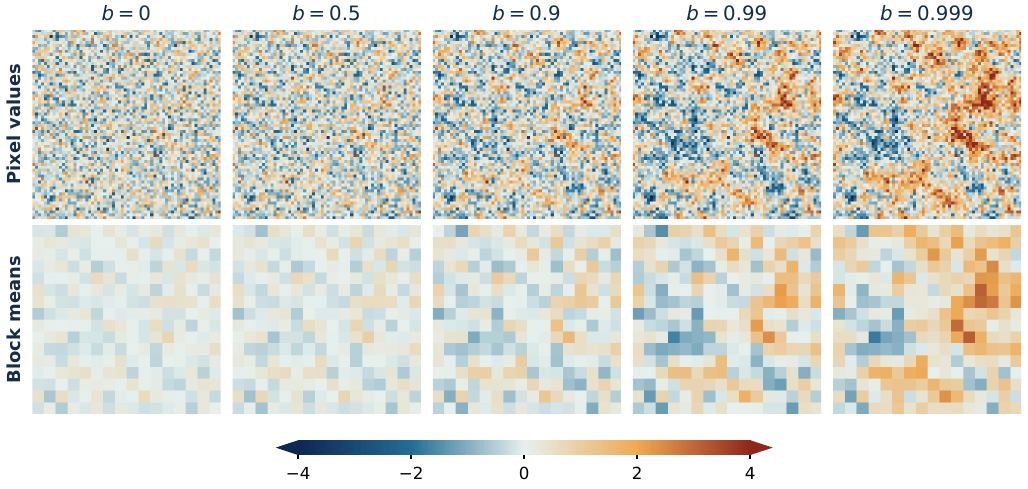}
\caption{\textbf{From independent pixels to collective fluctuations.}
Top row, five Gaussian fields on a periodic $64\times64$ lattice.
The coupling $b=\beta/\beta_c$ increases from left to right.
Each column uses the same underlying white noise, filtered
according to Eq.~\eqref{eq:filter}. The columns compare
different systems at a single time. Bottom row, each
square shows the mean of a nonoverlapping $4\times4$ block
above it. All panels use one color scale in units of the
conditional standard deviation. Values beyond the endpoints
are clipped for display only.}
\label{fig:blocks}
\end{figure*}

Pick a square of sixteen pixels in the first image of
Fig.~\ref{fig:blocks} and average their values. Positive and
negative fluctuations tend to cancel. If each pixel has unit
variance and the pixels are independent, the standard deviation
of their average is just $1/4$. Now repeat the experiment on
the last image. Neighboring pixels often fluctuate in the same
direction, so entire patches of color survive averaging.

A random field assigns a random variable $X_i$ to each site
$i$. A single image is one draw from their joint distribution.
In a Gaussian field every linear combination of the pixel
values is Gaussian, including the average we just measured.
Its variance provides a simple way to see what neighboring
sites share. For a block $\mathcal B$ of $m$ sites,
\begin{equation}
 \operatorname{Var}(\overline X_{\mathcal B})
 =\frac{1}{m^2}\sum_{i,j\in\mathcal B} C_{ij},
 \qquad C_{ij}=\operatorname{Cov}(X_i,X_j).
 \label{eq:block}
\end{equation}
There are $m$ diagonal terms and $m(m-1)$ terms involving
distinct pixels. Even modest correlations can matter when
many sites contribute to the same measurement.

\subsection{Local interactions and global spatial organization}

How could pixels on opposite sides of an image become
correlated if each interacts with only a few neighbors?
Consider an $L\times L$ square lattice with $N=L^2$ sites,
$L\geq3$, and unit spacing. Opposite edges are identified.
Each site has four axial and four diagonal neighbors. Let
$G$ be the symmetric adjacency matrix of this graph and
$\mathcal N_i$ the neighbors of $i$.

Cover one pixel and try to predict its value from all the
others. In the model used here the best mean-square prediction
is the average of its eight neighbors multiplied by a coupling
$b$. The remaining uncertainty has unit variance. In symbols,
\begin{equation}
 X_i\mid X_{-i}\sim\mathcal N\left(
 \frac{b}{8}\sum_{j\in\mathcal N_i} X_j,\,1\right).
 \label{eq:localfield}
\end{equation}
This spatial Markov property concerns the missing pixel in
a \emph{single} picture~\cite{besag,rue}. The temporal Markov
property in Sec.~\ref{sec:intro} concerns the next picture in
a movie. Equation~\eqref{eq:localfield} leaves the rule for
generating the next picture unspecified.

\begin{figure*}[t]
\centering
\includegraphics[width=.915\textwidth]{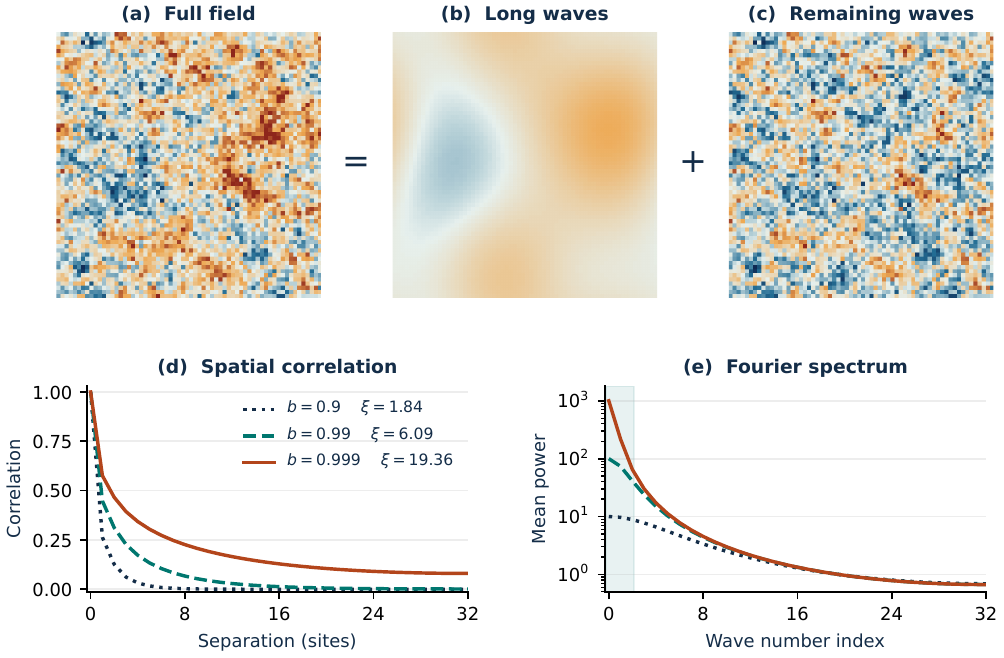}
\caption{\textbf{The same field seen at different spatial scales.}
(a) The last field in Fig.~\ref{fig:blocks}, with $b=0.999$.
(b) The contribution from the 13 Fourier indices with
$n_x^2+n_y^2\le4$, including the uniform mode. (c) All remaining
modes. The fields in (b) and (c) add to (a) before display
clipping. The lower panels show ensemble predictions on the
same lattice. (d) Normalized covariance along a horizontal line.
The legend gives the second-moment length in lattice units.
(e) Mean Fourier power on the horizontal frequency axis, on a
logarithmic vertical scale. Shading marks the part of that axis
included in (b). Line styles and colors match panel (d).}
\label{fig:waves}
\end{figure*}

\subsection{The Gaussian Markov random field model}

For the centered field, the joint law consistent with these
conditionals is~\cite{besag,rue,lev1}
\begin{align}
 p_b(x)&=\frac{(\det Q_b)^{1/2}}{(2\pi)^{N/2}}
             \exp[-x^\top Q_b x/2],\\
 Q_b&=I-bG/8,\qquad C_b=Q_b^{-1}.
 \label{eq:precision}
\end{align}
Completing the square in $x_i$ gives Eq.~\eqref{eq:localfield}.
The diagonal of the precision matrix $Q_b$ fixes the
conditional variance. The diagonal of $C_b$ gives the
variance of a pixel when its neighbors are unknown.

The largest eigenvalue of $G$ is eight, attained by the
uniform pattern. With the convention $Q_b=I-\beta G$,
the positive stability boundary is $\beta_c=1/8$, so
$b=8\beta$. We restrict attention to $0\le b<1$.
Figure~\ref{fig:movies} uses $b=0.996$ and the independent
temporal persistence parameter $a=0.94$.

The inverse in Eq.~\eqref{eq:precision} explains how local
interactions reach distant sites. Put $P_{\rm w}=G/8$,
the transition matrix of a walk that chooses one of the eight
neighbors uniformly. Then
\begin{equation}
 C_b=\sum_{\ell=0}^\infty b^\ell P_{\rm w}^{\,\ell}.
 \label{eq:walks}
\end{equation}
The entry $(P_{\rm w}^{\,\ell})_{ij}$ is the probability
of reaching $j$ from $i$ in $\ell$ steps. Longer walks carry
more weight as $b$ approaches one. The walk is a way of
counting spatial connections. Its steps have no assigned
duration in the physical movie.

\subsection{Entropy, correlations, and spatial structure}

The last image in Fig.~\ref{fig:blocks} looks more organized.
Does it have lower entropy? For continuous variables the
answer depends on which scale is held fixed. Using natural
logarithms and the same field units throughout, the joint
Gaussian differential entropy per site is~\cite{cover}
\begin{equation}
 \frac{H_b}{N}=\frac12\log(2\pi e)
              -\frac{1}{2N}\log\det Q_b .
 \label{eq:spatialentropy}
\end{equation}
For our choice of unit conditional variance, differentiating
and using $C_bQ_b=I$ gives
\begin{equation}
 \frac{d}{db}\frac{H_b}{N}=
 \frac{V_b-1}{2b},\qquad V_b=(C_b)_{ii},\quad b>0 .
 \label{eq:entropychange}
\end{equation}
Translation invariance makes $V_b$ the same at every site.
In Eq.~\eqref{eq:walks}, the walk can return to its starting
point in two steps. Thus $V_b>1$ for $b>0$, and the joint
entropy increases.

To separate the effect of amplitude, compare the field with
independent pixels having the same individual distributions.
The relative entropy to that product law, called the total
correlation, is
\begin{equation}
 \frac{\mathcal I_b}{N}=
 \frac12\log(2\pi e V_b)-\frac{H_b}{N}.
 \label{eq:dependence}
\end{equation}
On our $64\times64$ lattice, increasing $b$ from zero to
$0.999$ raises $V_b$ from 1 to 2.280 and $H_b/N$ from
1.419 to 1.486 nats. The total correlation per site rises
from zero to 0.345 nats. If we rescale each field to unit
marginal variance, its entropy per site instead falls by
exactly those 0.345 nats. The apparent paradox arises because
a single pixel becomes more variable while its neighbors
become more informative about it.

\subsection{The emergence of collective fluctuations}

One wave can change thousands of pixels at once. To see
which waves matter, expand the field in an orthonormal Fourier
basis with $k=2\pi(n_x,n_y)/L$. Write $c_i=\cos k_i$.
The eight neighbors give the precision eigenvalue $q_b(k)$
and the mean power $S_b(k)$,
\begin{align}
 q_b(k)&=1-\frac b4(c_x+c_y+2c_xc_y),\\
 S_b(k)&=\mathbb E|\widehat X(k)|^2=1/q_b(k).
 \label{eq:power}
\end{align}
For a real field, opposite Fourier coefficients are complex
conjugates. Starting with independent standard normal pixels
$\eta$, we generate each panel of Fig.~\ref{fig:blocks} by
\begin{equation}
 \widehat X_b(k)=\widehat\eta(k)/\sqrt{q_b(k)} .
 \label{eq:filter}
\end{equation}
At $b=0.999$, the 13 indices in Fig.~\ref{fig:waves}(b)
carry $28.0\%$ of the expected total power, compared with
$13/4096\simeq0.32\%$ for independent pixels. These percentages
refer to ratios of ensemble means. An individual picture can
give a different fraction.

At long wavelengths,
$q_b(k)=1-b+(3b/8)|k|^2+O(|k|^4)$.
A convenient spatial scale is the second-moment correlation
length. In this model the usual two-wave-number expression
simplifies exactly. With $k_1=(2\pi/L,0)$,
\begin{equation}
 \xi_b^2=
 \frac{S_b(0)/S_b(k_1)-1}{4\sin^2(\pi/L)}
 =\frac{3b}{8(1-b)} .
 \label{eq:xi}
\end{equation}
It grows from 1.84 lattice spacings at $b=0.9$ to 19.36
at $b=0.999$. On a finite torus this parameter measures
the width of the spectral peak. Periodic wraparound and
the uniform mode affect correlations at large separations.

There is a limit to this construction. At $b=1$ the uniform
mode has zero restoring strength, and the unconstrained
finite-volume Gaussian density cannot be normalized. We
approach this boundary from below. No choice of a symmetry-broken
phase is involved.

Does the growth of these collective patterns give the movie
a direction? For every $b<1$ in our range, inserting $C_b$
into Eq.~\eqref{eq:refresh} produces a reversible stationary
movie. Applying the shift in Eq.~\eqref{eq:lag} produces an
irreversible one at the original frame rate. Every point on
the curves in Fig.~\ref{fig:waves} is shared by the two movies.
To find where their arrows of time differ, we must specify
how one configuration evolves into the next.

\section{Different dynamics, identical snapshots}
\label{sec:dynamics}

\emph{How much can we learn about the arrow of time if we know everything about the stationary distribution of a physical system?}
Imagine receiving a photograph from each of a million independent runs of an experiment. Every pixel is measured exactly. Now trade those photographs for just two, taken a short time apart in the same run. What could the second experiment reveal that the first one cannot?

\subsection{How does a random field evolve?}

The spatial model tells us how to predict a missing pixel from its neighbors. We can turn this prediction into a physical rule for motion. Let each pixel relax toward its predicted value while receiving independent random kicks. A pixel brighter than its neighbors predict will tend to dim. How quickly it dims sets our unit of time.

We keep the periodic lattice and the distribution $p_b$ of Eq.~\eqref{eq:precision}, with $0\le b<1$. We now specify a continuous-time model, distinct from the discrete updates of Fig.~\ref{fig:movies}. Write the $N$ pixel values as a column $X_t$ and let
\begin{equation}
 dX_t=B X_t\,dt+\sqrt{2}\,dW_t,\qquad X_0\sim p_b .
 \label{eq:fieldOU}
\end{equation}
Here $W_t$ has $N$ independent standard Brownian components independent of $X_0$. We use dimensionless units with diffusion matrix $I$ and treat every field amplitude as even under time reversal. The matrix $B$ specifies how each pixel responds to the current image.

\begin{figure*}[t]
\centering
\includegraphics[width=.97\textwidth]{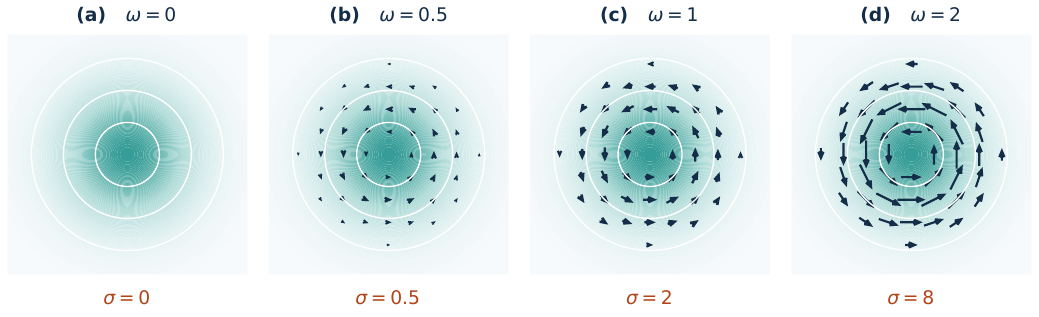}
\caption{\textbf{The same probability landscape, different probability currents.}
The two axes are the amplitudes of two fluctuating coordinates. Shading shows $p(x)/p(0)$ for a standard bivariate Gaussian. White circles mark equal densities. Arrows show the stationary current $\omega(-x_2,x_1)^\top p(x)$ on a common scale. A point near the center is visited often but moves little under the rotational drift. Far away the drift is strong but visits are rare. The current is largest at unit radius. The rates below the panels are in nats per unit time.}
\label{fig:currents}
\end{figure*}

\subsection{A reversible Gaussian dynamics}

For the relaxation rule just described, $B=-Q_b$. The deterministic drift at site $i$ is
\begin{equation}
 (-Q_b x)_i=-x_i+\frac{b}{8}\sum_{j\sim i}x_j .
\end{equation}
The second term is precisely the conditional mean in Eq.~\eqref{eq:localfield}. Although individual pixels keep fluctuating, there is no preferred direction of travel through the space of images. Indeed, at density $p_b$ the probability current is
\begin{equation}
 J(x)=Bx\,p_b(x)-\nabla p_b(x)=(B+Q_b)x\,p_b(x).
 \label{eq:configcurrent}
\end{equation}
The drift and diffusion contributions cancel at every configuration. This is detailed balance for the overdamped dynamics considered here~\cite{gl,dc}. In particular, watching a region brighten and then fade is as probable as watching the same sequence in reverse.

\subsection{Introducing irreversible circulation}

Consider first two independent coordinates of unit variance. Add a drift that turns the vector $(x_1,x_2)$ through a right angle and scales it by $\omega$. The extra drift is tangent to every circle in Fig.~\ref{fig:currents}. It carries probability around the center without moving it between circles. A long exposure recording only occupancy loses the sense of rotation.

How can we create circulation in a field with just one number per site? Give the left and right neighbors slightly different weights, as in asymmetric Gaussian spin dynamics~\cite{gl}. With $e_x$ one step to the right, define
\begin{align}
 (Sx)_i&=\tfrac12(x_{i-e_x}-x_{i+e_x}),\\
 B_\omega&=-Q_b+\omega S .
 \label{eq:asymdrift}
\end{align}
A bright spot now increases the drift of its right neighbor and decreases that of its left neighbor relative to pure relaxation. The field can transmit a fluctuation preferentially to the right even though no single image favors right over left. With the forward Fourier convention $e^{-ik\cdot r}$ each complex coefficient has phase velocity $-\omega\sin k_x$. The real cosine and sine amplitudes turn at signed frequency $\omega\sin k_x$. Different wavelengths generally turn at different rates.

\subsection{Why the stationary distribution remains unchanged}

For a Gaussian initial state, linear evolution preserves Gaussianity. The mean remains zero. The covariance stays equal to $C_b$ precisely when
\begin{equation}
 B C_b+C_b B^\top+2I=0 .
 \label{eq:balanceIII}
\end{equation}
Our difference operator satisfies $S^\top=-S$ and commutes with $C_b$ because both are translation invariant on the periodic lattice. Its two contributions to Eq.~\eqref{eq:balanceIII} therefore cancel.

More generally, we may replace $S$ by any real matrix $F$ satisfying
\begin{equation}
 B_\omega=-Q_b+\omega F,\qquad F C_b+C_b F^\top=0 .
 \label{eq:fcIII}
\end{equation}
In fact, Eq.~\eqref{eq:balanceIII} implies that every admissible extra drift has this form, since $(B+Q_b)C_b$ must be antisymmetric~\cite{gl,duncan}. The symmetric part of $C_b^{-1/2}B_\omega C_b^{1/2}$ is $-Q_b<0$, so the dynamics remains stable at every finite drive.

The resulting current $J_\omega(x)=\omega Fx\,p_b(x)$ has zero divergence. Probability enters each small region of configuration space as quickly as it leaves. Detailed balance requires the stronger condition $J_\omega=0$. The arrows in Fig.~\ref{fig:currents} represent this net flow across an ensemble. Individual noisy paths cross the circles freely.

\begin{figure*}[t]
\centering
\includegraphics[width=.95\textwidth]{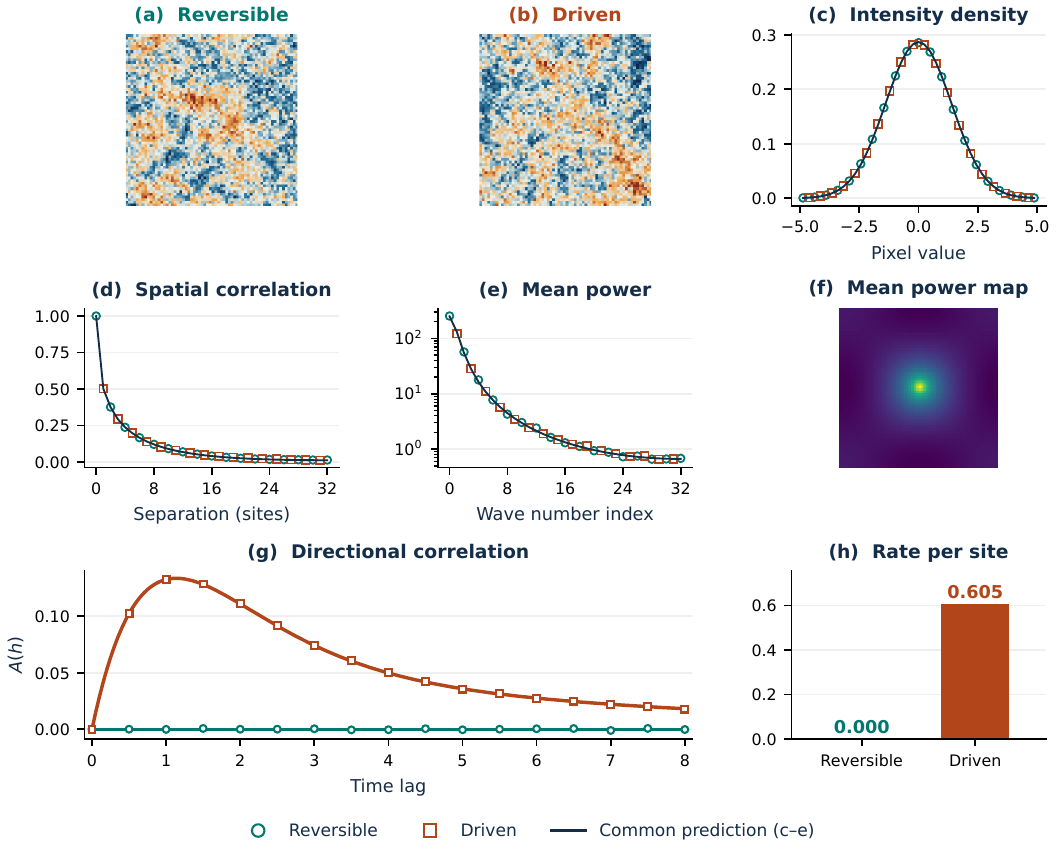}
\caption{\textbf{Identical spatial statistics, different temporal organization.}
(a,b) Independent snapshots on a $64\times64$ lattice at $b=0.996$, with $\omega=0$ and $1$, respectively, on the same color scale from $-4$ to $4$.
(c--e) Intensity histograms, horizontal correlations normalized by $V_b$, and horizontal cuts through the power spectrum. Symbols from 512 independent fields per model are shown at alternating bins for clarity. Both models have the same theoretical curves.
(f) Common theoretical log power, with the largest values in yellow at the center.
(g) Directional correlation from 512 independent pairs at each lag. Lines give Eq.~\eqref{eq:directionIII}. Pointwise error bars of 1.96 standard errors are smaller than the symbols. Initial fields are reused across lags.
(h) Exact entropy production rates per site computed from the specified drifts. These rates require dynamical information.}
\label{fig:compareIII}
\end{figure*}

\subsection{What static information cannot reveal}

For the stationary diffusion with unit diffusion matrix the relative entropy rate between forward and reversed paths is~\cite{maes,dc}
\begin{equation}
 \sigma=\int\frac{\|J_\omega(x)\|^2}{p_b(x)}\,d^Nx
 =\omega^2\operatorname{tr}(F C_b F^\top).
 \label{eq:rateIII}
\end{equation}
Under local detailed balance with a single thermal bath and the drive held fixed, this is the total entropy production rate in units of $k_{\rm B}$~\cite{seifert}. For a phenomenological field model we use its statistical meaning as directional evidence per unit time.

Since $C_b$ is positive definite, any fixed $F\ne0$ allows \emph{every rate from zero to arbitrarily large values at exactly the same stationary law}. This statement allows arbitrarily strong driving. Even the diffusion strength and the time unit remain fixed. In Fig.~\ref{fig:currents}, $\sigma=2\omega^2$, so doubling the current quadruples the rate.

Return now to the two photographs. If a pixel is bright in the first, is its right or left neighbor more likely to be bright in the second? Compare the two through
\begin{equation}
 \mathcal A(h)=\frac{\mathbb E[(SX_t)^\top X_{t+h}]}{NV_b}.
\end{equation}
This is half the difference between the rightward and leftward lagged correlations. Exchanging the images changes its sign because $S^\top=-S$~\cite{ohga}. The propagator $e^{B_\omega h}$ and Eq.~\eqref{eq:power} give, for $F=S$,
\begin{equation}
 \mathcal A(h)=\frac{1}{NV_b}\sum_k
 \frac{e^{-q_b(k)h}\sin k_x\,\sin(\omega h\sin k_x)}{q_b(k)} .
 \label{eq:directionIII}
\end{equation}
The initial slope has a direct physical interpretation in this model,
\begin{equation}
 \frac{\sigma}{N}
 =\frac{\omega^2}{N}\sum_k\frac{\sin^2 k_x}{q_b(k)}
 =\omega V_b\,\mathcal A'(0^+) .
 \label{eq:slopeIII}
\end{equation}
Reversing the drive reverses the slope while leaving the rate unchanged.

At $h=1$, Fig.~\ref{fig:compareIII}(g) gives $-0.00011\pm0.00028$ for the reversible field and $0.13244\pm0.00034$ for the driven field (one standard error). We sampled the exact Gaussian transition, with Fourier multiplier $\exp[-(q_b(k)+i\omega\sin k_x)h]$ and innovation power $(1-e^{-2q_b(k)h})/q_b(k)$. The corresponding exact rates per site are zero and $0.60512$. A nonzero population asymmetry rules out reversibility. A zero at one lag alone cannot establish it.

\subsection{The limits of equilibrium information geometry}

The Fisher metric of the spatial family measures how distinguishable images become as their distribution changes~\cite{lev1,lev2}. Along the circulation parameter, $\partial_\omega\log p_b(x)=0$ for every image. Thus the Fisher information about $\omega$ is zero even for an arbitrary number of independent photographs. This statement concerns one-time data. A scalar record may identify the magnitude of the drive through its autocovariance even though it cannot identify its sign. Including $\omega$ as a coordinate of the static model gives a degenerate metric. No curvature computed solely from the common spatial family can separate these dynamics.

The path laws tell a different story. Let $\mathbb P_\omega^T$ denote the stationary movie of duration $T$. The drift change formula for diffusions~\cite{karatzas,pantazis} gives
\begin{equation}
 D_{\rm KL}(\mathbb P_\omega^T\Vert\mathbb P_{\omega'}^T)
 =\frac{T}{4}(\omega-\omega')^2
 \operatorname{tr}(F C_b F^\top).
\end{equation}
Indeed the mean squared drift difference is constant in time by stationarity. The factor $1/4$ comes from the noise covariance $2I\,dt$. The finite-time change of measure follows by localization since both linear diffusions are nonexplosive. Taking the second derivative in $\omega'$ at $\omega$ and dividing by $T$ yields the path Fisher information rate. Time reversal flips the current, corresponding to $\omega'=-\omega$. Consequently,
\begin{equation}
 \boxed{\mathcal I_{\rm state}=0,\qquad
 \mathcal I_{\rm path}=\tfrac12\operatorname{tr}(F C_b F^\top),
 \quad \sigma=2\omega^2\mathcal I_{\rm path}.}
 \label{eq:infoIII}
\end{equation}

There is a further surprise. A movie of any \emph{single} pixel, however long, is reversible in this model. Its stationary scalar Gaussian law is fixed by an even autocovariance, which survives reversal of all observation times. Two neighboring pixels can instead reveal which one tends to brighten first. Where, in the joint statistics of two frames, does this distinction reside?

\section{Where the arrow of time becomes visible}
\label{sec:visibility}

\emph{How can an irreversible world emerge from individually reversible observations?}
Give two observers the brightness records of neighboring pixels in Fig.~\ref{fig:neighbors}(a). Each observer can estimate how long a fluctuation persists. Neither can tell from their own record which way the movie runs. Now let them synchronize their clocks and compare notes. Does a bright pixel on the left predict a bright pixel on the right as well as the right predicts the left?

\subsection{From individual configurations to pairs of observations}

\begin{figure*}[t]
\centering
\includegraphics[width=.89\textwidth]{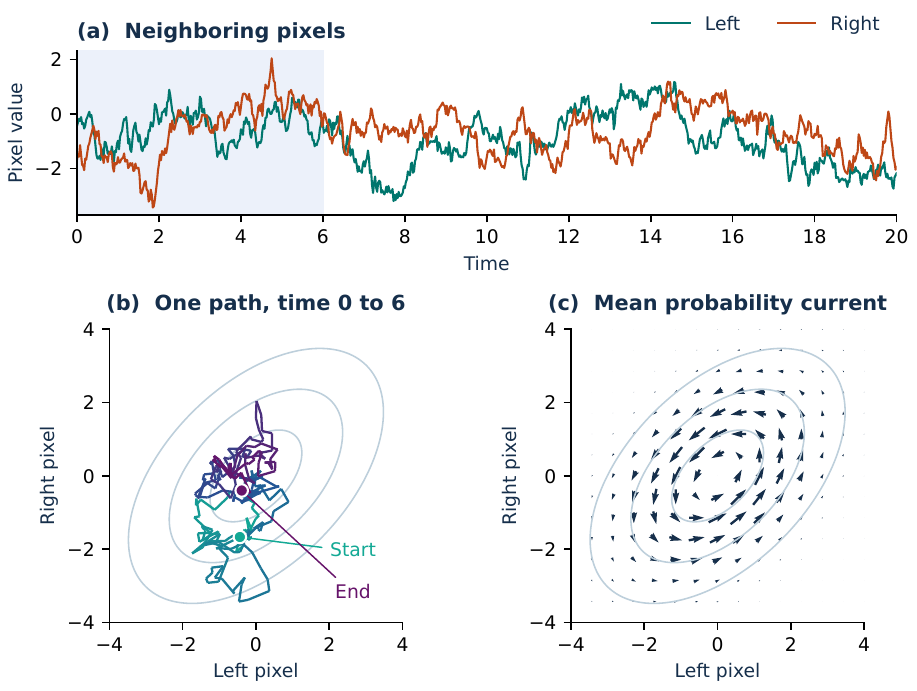}
\caption{\textbf{Reversible pixels, irreversible relationships.}
(a) Two adjacent pixels along a row of the stationary $64\times64$ field with $b=0.996$ and $\omega=1$. The time step is $0.025$, using exact Gaussian transitions.
(b) The shaded interval plotted as a trajectory in the plane of the two readings. Color progresses from green to purple. Ellipses are contours of the stationary joint density.
(c) The exact stationary probability current integrated over all other pixels. The counterclockwise bias is an ensemble property. It need not be apparent in one short record.}
\label{fig:neighbors}
\end{figure*}

Call the two readings $L_t$ and $R_t$. A simple experiment is to multiply the first reading on the left by the second on the right, then repeat with the roles exchanged. For a separation $h$, half the difference is
\begin{equation}
 a_h(t)=\tfrac12(L_t R_{t+h}-R_t L_{t+h}).
 \label{eq:areaIV}
\end{equation}
Swapping the frames reverses its sign. Geometrically, $a_h$ is the signed area of the triangle joining the origin to the two consecutive points in Fig.~\ref{fig:neighbors}(b). A counterclockwise turn contributes positively. A single turn can occur by chance in either direction. What matters is whether the areas cancel on average~\cite{neu,strang}.

For the neighbors in Fig.~\ref{fig:neighbors}, translation invariance gives $\mathbb E a_h=V_b\mathcal A(h)$. Thus the directional correlation of Sec.~\ref{sec:dynamics} has a geometric interpretation that requires only two pixel values in each frame.

\subsection{Time-lagged correlations}

To perform the same comparison for every pair of pixels, introduce the lagged covariance of the centered stationary field,
\begin{equation}
 C(h)=\mathbb E[X_{t+h}X_t^\top],\qquad C(0)=C_b .
\end{equation}
The row labels the later pixel and the column labels the earlier one. Stationarity implies $C(-h)=C(h)^\top$. In particular, every diagonal entry is even in $h$. Any difference between forward and backward playback must therefore enter through correlations between distinct coordinates for a Gaussian field.

Stacking the earlier image above the later one gives the covariance
\begin{equation}
 \Sigma_h=
 \begin{pmatrix}
 C_b&C(h)^\top\\ C(h)&C_b
 \end{pmatrix}.
 \label{eq:pairIV}
\end{equation}
Swapping the images leaves the two diagonal blocks untouched and exchanges the other two. For Gaussian observations, these blocks and the stationary mean specify the entire pair distribution.

\subsection{The antisymmetric component of temporal covariance}

The two parts of the lagged covariance respond differently when we reverse playback,
\begin{equation}
 C_{\rm sym}(h)=\tfrac12[C(h)+C(h)^\top],
\end{equation}
\begin{equation}
 \boxed{C_{\rm asym}(h)=\tfrac12[C(h)-C(h)^\top]}. 
 \label{eq:oddIV}
\end{equation}
The first part survives unchanged. The second changes sign. In the driven lattice, an entry of $C_{\rm asym}$ with row $R$ and column $L$ is precisely $\mathbb E a_h$.

For any stationary, jointly Gaussian process with all coordinates even under time reversal, we have the following criterion~\cite{tongIV},
\begin{equation}
 \boxed{\text{Reversibility}\ \Longleftrightarrow\
 C_{\rm asym}(h)=0\quad\text{for all }h.}
 \label{eq:criterionIV}
\end{equation}
Here reversibility means equality in law of every finite sequence and its time reflection. Necessity follows by taking two times. For sufficiency, choose any collection $t_1,\ldots,t_m$. The $(i,j)$ block of its covariance is $C(t_i-t_j)$. Reflection replaces it by its transpose. If each block is symmetric, the entire covariance and the mean are preserved. Joint Gaussianity then gives equality in law. No Markov assumption enters this argument. Outside the Gaussian setting higher-order correlations can distinguish sequences with identical covariances.

\begin{figure*}[t]
\centering
\includegraphics[width=.85\textwidth]{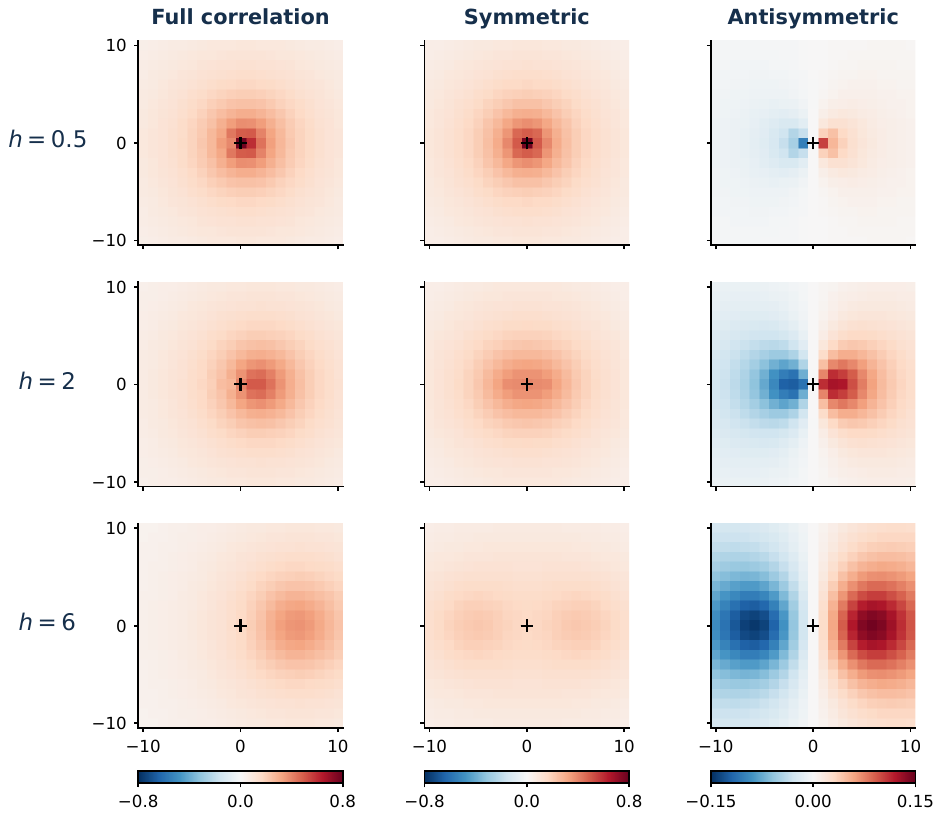}
\caption{\textbf{The antisymmetric signature of time.}
Each map shows displacements from $-10$ to $10$ sites horizontally and vertically about the reference pixel (cross). Rows correspond to increasing time lags in the field of Fig.~\ref{fig:neighbors}. The left column gives the exact correlation with the reference pixel at the earlier time. The middle and right columns give its even and odd parts under spatial inversion. Their sum recovers the left column. Each column uses a fixed scale across lags, with a narrower range for the signed difference. Reversing the movie interchanges red and blue in the last column.}
\label{fig:mapsIV}
\end{figure*}

Figure~\ref{fig:mapsIV} makes the criterion visible. Let $r$ be a lattice displacement and write $G_h(r)=C(h)_{i+r,i}/V_b$. From $C(h)=e^{B_\omega h}C_b$ for $h\ge0$ and $F=S$ we obtain
\begin{equation}
 G_h(r)=\frac{1}{NV_b}\sum_k
 \frac{e^{-q_b(k)h}}{q_b(k)}
 \cos(k\cdot r-\omega h\sin k_x).
 \label{eq:mapIV}
\end{equation}
Translation invariance turns matrix transposition into $r\mapsto-r$. At $h=2$ the correlation one site to the right is $0.489$, compared with $0.267$ to the left. Their average, $0.378$, reports how much the two neighbors remember. Half their difference, $0.111$, reports which side remembers more. At $h=6$ the strongest contrast has moved several sites away.

\subsection{Probability currents and stochastic circulation}

How does an imbalance between two pictures relate to the continuous flow of probability? For the linear diffusion of Eq.~\eqref{eq:fcIII}, define $H=C_{\rm asym}'(0^+)$. Direct differentiation gives
\begin{align}
 H&=\tfrac12(B_\omega C_b-C_b B_\omega^\top)
 =\omega F C_b,\\
 J_\omega(x)&=H C_b^{-1}x\,p_b(x).
 \label{eq:currentIV}
\end{align}
The symmetric contribution $-I$ to $C'(0^+)$ cancels. With the stationary covariance known, the initial antisymmetric slope therefore specifies the entire current in this model~\cite{gl,strang}.

For Fig.~\ref{fig:neighbors}(c), let $z=(L,R)^\top$ and restrict $H,C_b$ to the corresponding two rows and columns, obtaining $H_2,C_2$. Gaussian conditioning gives $\mathbb E[X\mid z]=C_{b,:,2} C_2^{-1}z$, where $C_{b,:,2}$ collects the two selected columns. Integrating the selected components of the full current over the remaining coordinates thus yields $H_2 C_2^{-1}z\,p_2(z)$, with $p_2$ the marginal density. This calculation does not assume that the two pixels evolve autonomously.

\subsection{Entropy production as directional evidence}

A signed area tells us which way a pair tends to turn. How much evidence does the entire movie carry? For continuous observation, Eq.~\eqref{eq:rateIII} becomes
\begin{equation}
 \boxed{\sigma=\operatorname{tr}(H C_b^{-1}H^\top).}
 \label{eq:contIV}
\end{equation}
This expression uses the unit diffusion matrix of Sec.~\ref{sec:dynamics}. It weights the measured asymmetry by the spatial precision. Opposite senses of circulation yield the same rate.

For a camera taking a complete image every $h>0$, denote the stationary pair law by $P_h$ and its swapped law by $P_h^R$. The recorded field is a stationary Markov chain. Factoring its path density into transitions gives one copy of the mean pair log likelihood ratio per step~\cite{rp12,maes}. Its observable rate is therefore
\begin{equation}
 \sigma_h=\frac1h D_{\rm KL}(P_h\Vert P_h^R)\le\sigma .
 \label{eq:pairrateIV}
\end{equation}
The inequality follows because discarding the motion between frames cannot increase relative entropy~\cite{cover}. For a partial record with memory, pair evidence alone need not give the path rate.

For our lattice the forward and backward transitions share the same innovation power $(1-e^{-2q_b(k)h})/q_b(k)$. Their conditional means differ by the Fourier multiplier $-2i e^{-q_b(k)h}\sin(\omega h\sin k_x)$. Taking half the mean squared difference in units of the innovation variance yields
\begin{equation}
 \boxed{\frac{\sigma_h}{N}=\frac{2}{Nh}\sum_k
 \frac{\sin^2(\omega h\sin k_x)}{e^{2q_b(k)h}-1}.}
 \label{eq:sampleIV}
\end{equation}
The sum runs over the full Fourier lattice, counting the two real coordinates of each conjugate pair. As $h\downarrow0$ it recovers Eq.~\eqref{eq:slopeIII}. At fixed lattice size its first correction is
\begin{equation}
 \frac{\sigma-\sigma_h}{N}
 =\frac{\omega^2 h}{N}\sum_k\sin^2 k_x+O(h^2).
\end{equation}

For the three rows of Fig.~\ref{fig:mapsIV}, the recorded rates per site are $0.37456$, $0.06731$, and $0.00751$ nats per unit time. The last row retains a conspicuous spatial asymmetry but only $1.24\%$ of the continuous rate. The visual contrast of a correlation map can be a poor guide to the amount of evidence accumulated per unit time.

A single nonzero antisymmetric entry suffices to reject reversibility at the population level. A symmetric pair at one lag establishes reversibility of the full Markov chain sampled at that interval, while the underlying continuous process may still dissipate. Given only a short movie and no label indicating its direction, how should we decide which way it was played?

\section{Learning the direction of time}
\label{sec:learning}

\begin{figure*}[t]
\centering
\includegraphics[width=.97\textwidth]{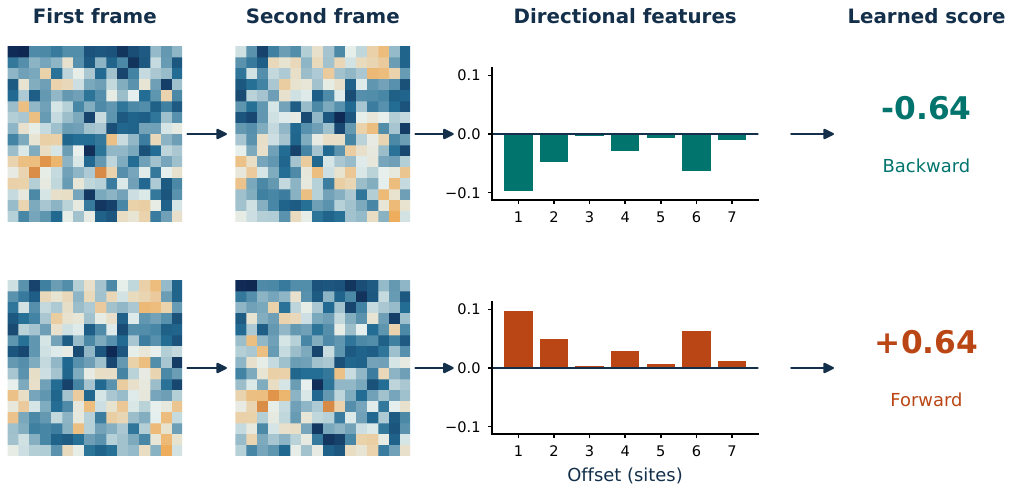}
\caption{\textbf{Teaching a machine to recognize the arrow of time.}
The same two frames appear in both orders. The bars give the seven spatially averaged signed areas of Eq.~\eqref{eq:featuresV}. Reversal changes every sign, including that of the fitted logistic score. The top row is the actual forward realization ($h=8$). Both the learned rule and the ideal observer (log odds $-0.99$) favor the wrong orientation. The two rows illustrate one trial and are never counted as independent observations.}
\label{fig:teach}
\end{figure*}

\emph{Which relationships between pixels should we keep when the camera cannot report them all?} Consider the two rows of Fig.~\ref{fig:teach}. We know which row runs forward because we recorded the movie. A viewer has access only to the pictures. What would an ideal viewer look for, and how closely can a machine trained on examples reproduce that decision?

\subsection{The arrow of time as a binary classification problem}

We record a stationary pair separated by $h$, toss a fair coin, and either keep or reverse its order. Let $x,y$ denote the frames as presented. Write $p_h(x,y)$ for their density under forward playback. The two hypotheses have equal prior probabilities, so the log odds in favor of forward playback are~\cite{decision,seif}
\begin{equation}
 \boxed{\Lambda_h(x,y)=\log\frac{p_h(x,y)}{p_h(y,x)}.}
 \label{eq:oddsV}
\end{equation}
Choose forward for positive scores, backward for negative scores, and toss a coin for a tie. This minimizes the probability of error. A score of $\log 3$, for example, gives forward playback a posterior probability of $3/4$. A negative score can occur even during a forward experiment.

\subsection{The optimal direction-of-time classifier}

For the driven field of Eq.~\eqref{eq:asymdrift}, the second frame has the form $y=A x+\epsilon$, with $A=e^{B_\omega h}$ and independent Gaussian noise of covariance $W=C_b-A C_b A^\top$. Under reversed playback the conditional mean becomes $A^\top x$ and the noise covariance stays the same. Indeed $A,A^\top,C_b$ are diagonal in a common Fourier basis. Thus the two predictions have equal squared length in the metric $W^{-1}$. Expanding the two Gaussian log densities cancels both squared lengths and the common term in $y$. What remains is
\begin{align}
 \Lambda_h(x,y)&=y^\top W^{-1}(A-A^\top)x \nonumber\\
 &=\boxed{x^\top M_h y},\qquad
 M_h=(A^\top-A)W^{-1}.
 \label{eq:bilinearV}
\end{align}
Since $M_h^\top=-M_h$, transposing the frames flips the decision. For row B of Fig.~\ref{fig:movies}, substituting $A=aP$ and $W=(1-a^2)C$ gives $a\,y^\top C^{-1}(P-P^\top)x/(1-a^2)$. A half turn has $P=P^\top$ and gives zero evidence when used as the observed shift.

The qualification about the Fourier basis matters. For a general centered stationary Gaussian pair, let its precision have blocks $U,D,D^\top,V$ in row order. Direct subtraction gives
\begin{align}
 \Lambda_h={}&x^\top(D^\top-D)y \nonumber\\
 &+\tfrac12[y^\top(U-V)y-x^\top(U-V)x].
\end{align}
The purely bilinear rule holds exactly when $U=V$. Equal marginal covariances alone do not guarantee this. For a longer, fully observed stationary Markov movie the pair scores add, since the stationary density factors telescope.

\subsection{What does an observer need to learn?}

Each independent entry of $M_h$ multiplies a difference $x_i y_j-x_j y_i$. This is twice the signed area introduced in Sec.~\ref{sec:visibility}. Translation symmetry gives equal weights to pairs with the same displacement. Define
\begin{equation}
 f_r(x,y)=\frac{1}{2N}\sum_i
 (x_i y_{i+r}-x_{i+r}y_i).
 \label{eq:featuresV}
\end{equation}
The optimal score is a weighted sum of these areas. With all distinct offsets up to sign, a linear classifier on $f_r$ can therefore represent the exact log odds. Positive rescaling preserves decisions but changes the calibrated odds.

For intuition, expand $A=I+h B_\omega+O(h^2)$ and $W=2hI+O(h^2)$. Then $M_h=-\omega S+O(h)$, so the leading score is $\omega N f_{e_x}$. At short lags one pooled nearest-neighbor area has a physical justification. At longer lags a fluctuation can travel farther. Figure~\ref{fig:teach} uses just the horizontal offsets $r=j e_x$, $j=1,\ldots,7$. This restricted set need not reproduce the full two-dimensional kernel.

\subsection{Classification accuracy and entropy production}

How often will the ideal observer be right? For equal priors the best accuracy is
\begin{equation}
 p_*=\tfrac12(1+\|P_h-P_h^R\|_{\rm TV}),
\end{equation}
where total variation is half the integral of the absolute density difference. By contrast, the mean forward score is $D_{\rm KL}(P_h\Vert P_h^R)=h\sigma_h$ for the complete Markov field~\cite{rp12,cover}. A correct sign counts once regardless of confidence. A large log odds contributes proportionally more to the mean evidence.

For our field the optimal accuracy can be calculated without training or sampling. Given a forward first frame $x$, let $d^2=\|W^{-1/2}(A-A^\top)x\|^2$. The score is Gaussian with mean $d^2/2$ and variance $d^2$, so its conditional error is $\Phi(-d/2)$, with $\Phi$ the standard normal distribution function and ties split equally. In a real Fourier basis $d^2$ is a sum of independent squared standard normals weighted by
\begin{equation}
 v_k=\frac{4\sin^2(\omega h\sin k_x)}{e^{2q_b(k)h}-1}.\label{eq:weightsV}
\end{equation}
Each conjugate pair supplies two real coordinates. Using the Gaussian tail integral~\cite{craigV} and the same averaging method used in multichannel detection~\cite{simon} gives
\begin{equation}
 \boxed{p_*=1-\frac1\pi\int_0^{\pi/2}
 \prod_k\left(1+\frac{v_k}{4\sin^2\theta}\right)^{-1/2}d\theta.}
 \label{eq:accuracyV}
\end{equation}
Indeed the integrand is the expectation of $\exp[-d^2/(8\sin^2\theta)]$. Whereas $h\sigma_h=\tfrac12\sum_k v_k$, accuracy depends on how that sum is distributed among modes.

At fixed finite size, $p_*$ approaches $1/2$ both as $h\to0$ and as $h\to\infty$. In the first case there is too little time for a single pair to accumulate evidence. In the second, the field has forgotten its initial state. This is a fixed two-frame experiment. A faster camera recording for a fixed duration can always discard extra frames to reproduce a nested coarser schedule.

\begin{figure*}[t]
\centering
\includegraphics[width=.97\textwidth]{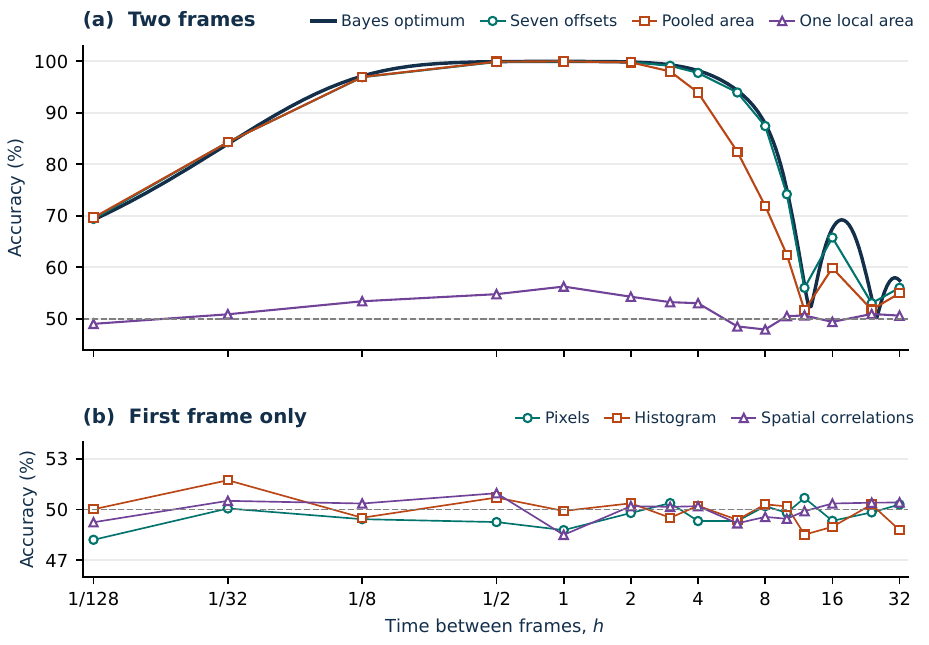}
\caption{\textbf{How accurately can we recognize the direction of time?}
(a) The dark curve is the population Bayes accuracy from Eq.~\eqref{eq:accuracyV}. Symbols show held-out accuracy for logistic regression using seven horizontal offsets, the pooled nearest-neighbor area, or the area of one fixed horizontal edge. Lines between symbols guide the eye.
(b) First-frame controls on a magnified vertical scale. The dashed line is chance. Each marker uses 8192 independent test pairs. The time axis is logarithmic.}
\label{fig:accuracyV}
\end{figure*}

\subsection{Learning irreversibility from finite data}

To avoid near-perfect decisions across most of the experiment, we use a smaller periodic lattice ($16\times16$) and a weaker drive ($\omega=0.65$), keeping $b=0.996$. At each of 15 lags we generate independent training and test sets of 2048 and 8192 stationary pairs by the exact transition of Sec.~\ref{sec:dynamics}. Each pair receives one independent fair orientation after splitting. No realization occurs in both sets. We fit separate ridge-regularized logistic regressions at each lag, with no intercept and feature scales estimated on training data alone. Static controls use the first displayed frame, its intensity histogram, or its spatial autocorrelations.

At $h=1$, a single edge achieves $56.3\%$ accuracy, while pooling the same area over the lattice achieves $99.96\%$. At $h=8$, pooling nearest neighbors yields $71.9\%$. The seven-offset rule reaches $87.4\%$, close to the population optimum of $87.9\%$. The ideal accuracy falls to $56.6\%$ at $h=12$ and rises again to $67.5\%$ at $h=16$. The oscillatory factors in $v_k$ allow partial recovery after a minimum.

Each static feature has population accuracy $1/2$ for any fixed classifier under the fair prior. Conditional on the fitted model, the test standard error is at most $0.56$ percentage points. This excludes variation from retraining. In 20 independent repetitions with 4096 test pairs each, the seven-offset accuracy at $h=8$ averaged $86.78\%$ (pointwise 95\% interval for the mean, $86.55$--$87.01\%$). The paired gain over the single pooled offset was $15.45\pm0.36$ percentage points (95\% half-width). See the accompanying Supplemental Material for the protocol and controls. In two independent controls, zero drive and a half-lattice shift with relaxation, all six fitted rules score between $49\%$ and $51\%$. The theoretical log odds vanish identically in both controls.

The experiment suggests a further question. If different patterns contribute different amounts of directional evidence, which spatial scales carry most of the arrow of time?

\section{How criticality changes the number of modes needed}
\label{sec:spectrum}

What does an observer gain when the longest waves live longer? We first answer this question for the local scalar field. We then change the current at fixed snapshot law to see which conclusions depend on the mechanism of motion.

\subsection{Decomposing a random field into collective modes}

A stripe can change position without changing its contrast. In a Fourier description, its cosine and sine amplitudes rotate into one another. The squared distance from the origin measures the strength of the pattern, while the sense of rotation records its direction of motion. This suggests measuring irreversibility separately at each wavelength~\cite{nardini,seara,sek}.

Keep the scalar field, periodic lattice and unit diffusion of Sec.~\ref{sec:dynamics}. In Fourier coordinates, let the drift multiplier be $-q_b(k)-i\nu_k$, with $\nu_{-k}=-\nu_k$ modulo reciprocal lattice vectors. Each conjugate pair describes one real plane. Its two coordinates relax at rate $q_b(k)$ and turn at angular speed $|\nu_k|$. Self-conjugate modes are real and cannot turn. The stationary power and the decay time of the correlation envelope are
\begin{equation}
 S_b(k)=1/q_b(k),\qquad \tau_k=1/q_b(k).
\end{equation}
Their numerical equality follows from our noise normalization. Neither quantity reveals the angular speed.

\subsection{Where is entropy produced?}

The squared current velocity in a rotating plane is the squared angular speed times the squared radius. Averaging over that radius gives $2\nu_k^2/q_b(k)$ per plane. Equivalently, summing over the full lattice of wave vectors gives
\begin{equation}
 \boxed{\sigma=\sum_k\sigma_k,\qquad \sigma_k=\nu_k^2\tau_k.}
 \label{eq:weightsVI}
\end{equation}
Each of $k$ and $-k$ contributes half the plane's rate. In this convention a band closed under conjugation contains as many real coordinates as wave vectors. A large fluctuation contributes little if it barely turns. In particular, the spatial average is the most powerful mode for $b>0$ and carries exactly zero directional evidence here.

\subsection{Two frames and a limited view of the field}

Let $m_L=1-b>0$, $N=L^2$ and $k=2\pi n/L$ with signed integer index $n$. Keep the disk $K_R=\{k:|n|\le R\}$ and write $M=|K_R|$ for its real dimension. We use complete shells, including the uninformative mean, and the same disk in both frames. Assume that the observer knows the law, that $h>0$ and $\omega\ne0$ are fixed, and that the local drift of Eq.~\eqref{eq:asymdrift} acts throughout. Each retained plane evolves independently of the omitted ones, so the decision rule and Eq.~\eqref{eq:accuracyV} restrict exactly to this disk.

Define $V_L=\sum_{K_R}v_k$, twice the relative entropy of the observed pair. The optimal error tends to zero exactly when $V_L$ diverges (Supplemental Material). For $R\to\infty$ and $R/L\to0$, we find
\[
 \boxed{\displaystyle V_L\asymp \frac{M^2}{N m_L+M}.}
\]
The symbol $\asymp$ means upper and lower bounds by constant multiples, independent of $L$. To see the scaling, $q_b(k)$ is comparable to $m_L+|k|^2$ at long wavelengths. Equation~(46) then gives $v_k\asymp k_x^2/(m_L+|k|^2)$. The largest possible order of one contribution is $(R/L)^2/[m_L+(R/L)^2]$. A fixed fraction of the disk attains this order, namely the outer half in radius with $|k_x|\ge |k|/2$. Multiplying by $M\sim\pi R^2$ proves the estimate.

\subsection{A fixed target and a vanishing error}

Let $M_p$ denote the smallest disk size attaining a fixed success probability $1/2<p<1$. For fixed mass $m>0$, the asymptotic budget is
\[
 \frac{M_p}{\sqrt N}\longrightarrow
 \frac{\Phi^{-1}(p)\sqrt{e^{2mh}-1}}{|\omega|h\sqrt{\pi}}.
\]
Here $\Phi$ is the standard normal distribution function. At $m_L=\kappa/L^2$ for fixed $\kappa>0$, $M_p$ stays bounded. A finite collection of low modes now retains a finite amount of evidence as $L$ grows. One can choose a sufficiently large fixed disk for any fixed target below certainty. The constant depends on the drive, target, lag and $\kappa$.

For Fig.~\ref{fig:budget} we evaluated successive complete shells by monotone search. At $L=8192$ the smallest disks attaining $90\%$ contain 10893 coordinates at $m_L=0.004$, 2441 at $m_L=1/L$ and 941 at $m_L=16/L^2$. Keeping 941 throughout gives accuracies of $54.65\%$, $71.99\%$ and $90.09\%$ at that size. The neighboring shell with 933 coordinates reaches only $89.99\%$ in the critical window. Two independent integral representations agree at each threshold (Supplemental Material).

For error tending to zero the requirement is stronger. Within the same family of growing subextensive disks,
\[
 \boxed{\displaystyle p_*\to1\quad\Longleftrightarrow\quad
 \frac{M}{\sqrt{1+N m_L}}\to\infty.}
\]
With $M\sim N^\alpha$, the threshold exponent is $1/2$ at fixed mass and zero in the critical window. Zero means that \emph{any diverging} disk suffices there. A fixed disk has nonzero limiting error. For intermediate $m_L\asymp L^{-\gamma}$, $0<\gamma<2$, the threshold is $(2-\gamma)/4$. This law describes the prescribed low-pass camera. An observer free to select isolated modes from the bulk could instead collect a growing set with finite evidence per coordinate even at fixed mass.

\begin{figure*}[t]
\centering
\includegraphics[width=.98\textwidth]{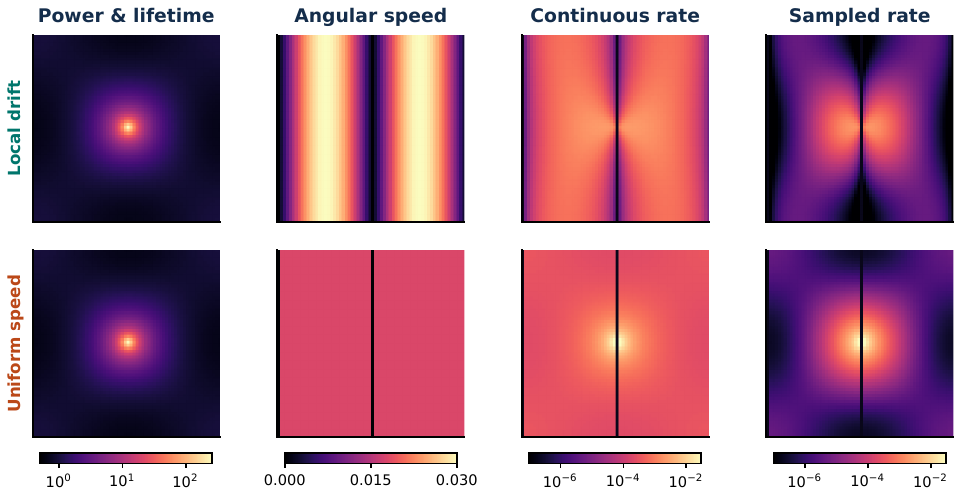}
\caption{\textbf{Where does the arrow of time reside?}
Each square is the Fourier lattice centered at zero, with $k_x$ horizontal and $k_y$ vertical, both spanning $[-\pi,\pi)$. Power and relaxation time share a map in our units. The second column shows $|\nu_k|$. The last two show rates per real coordinate in continuous time and at frame spacing $h=3$. Scales are logarithmic except for speed. Zeros and values below the displayed range are dark. The two rows have identical power and the same total continuous rate, but differ in the wavelengths that carry it.}
\label{fig:mapsVI}
\end{figure*}

\subsection{Spatial scales and irreversible currents}

We compare two ways of moving the same patterns. The nearest-neighbor difference of Eq.~\eqref{eq:asymdrift} and a second, spatially nonlocal drive have frequencies
\begin{align}
 \nu_k^{\rm loc}&=\omega\sin k_x,\\
 \nu_k^{\rm uni}&=\Omega\,\operatorname{sgn}(\sin k_x).
 \label{eq:drivesVI}
\end{align}
We set both to zero on $k_x=0$ and the Nyquist line $k_x=-\pi$ for even $L$. In the second field every active plane turns at the same speed. This is a discrete Hilbert transform along each row. It requires couplings over many sites. It does not translate every wavelength by the same distance. Both drives are real skew operators in pixel coordinates and commute with $Q_b$, so both preserve exactly the same Gaussian law.

To isolate the distribution of dissipation across scales in Fig.~\ref{fig:mapsVI}, set $L=64$, $b=0.996$, $\omega=0.03$ and choose
\begin{equation}
 \Omega^2=\omega^2
 \frac{\sum_k\sin^2 k_x/q_b(k)}
      {\sum_{k:\,\sin k_x\ne0}1/q_b(k)} .
 \label{eq:matchVI}
\end{equation}
This gives $\Omega\simeq0.01779$ and $\sigma=2.23072$ nats per unit time for each complete field. The weak drives keep two-frame classification away from saturation. We match rates on this finite lattice only.

\subsection{Critical slowing down and dissipative amplification}

As $b$ approaches one, broad fluctuations persist longer~\cite{critical}. Write $m=1-b$ and $c_b=3b/8$. At small wave number,
\begin{equation}
 q_b(k)=m+c_b|k|^2+O(|k|^4).
\end{equation}
For local drift the low-frequency contribution is approximately $\omega^2 k_x^2/(m+c_b|k|^2)$. The longer lifetime is offset by a smaller angular speed. For uniform speed the numerator stays equal to $\Omega^2$ on active modes. A ring of radius $k$ and width $dk$ then contributes proportionally to $dk/k$ above the mass cutoff. Each octave of long wavelengths contributes approximately the same amount of dissipation.

The distinction extends beyond the two examples. Any fixed finite-range, translation-invariant skew drift on a scalar lattice has an odd, smooth frequency symbol. It vanishes at least linearly at the origin. With this quadratic dispersion its mode rates remain bounded there. The nonlocal drive evades the argument because its symbol is discontinuous. Critical slowing down alone does not imply concentration of dissipation at long wavelengths.

\subsection{Recovering irreversibility from a small number of modes}

We now ask what fraction of the continuous entropy production these same disks capture. The continuous fraction is $F(K)=\sum_{k\in K}\sigma_k/\sigma$. Consider $m=\kappa/L^2$ with fixed $\kappa>0$, fixed nonzero drive amplitudes, and $R=L^\alpha/\sqrt{\pi}$, $0<\alpha<1$. The number retained is asymptotic to $N^\alpha$. We obtain
\begin{equation}
 \boxed{\lim_{L\to\infty} F(K_R)=
 \begin{cases}
 0&\text{local drift},\\
 \alpha&\text{uniform speed}.
 \end{cases}}
 \label{eq:limitVI}
\end{equation}

For local drift, the mode rates are uniformly bounded and a fixed region away from zero supplies a positive rate per site. Thus even the best set of $o(N)$ coordinates in complete planes retains a vanishing share. For the disk, a sector with $|k_x|\ge |k|/2$ supplies a matching lower bound of order $R^2$ to the numerator.

For uniform speed, put $c=3/8$. On the disk the rate per lattice site is
\begin{equation}
 \frac{1}{N}\sum_{K_R}\sigma_k
 =\frac{\Omega^2}{2\pi c}\log R+O(1).
\end{equation}
Indeed, replacing $L^2q_b(2\pi n/L)$ by $\kappa+4\pi^2c|n|^2$ in the reciprocal costs $O(L^{-2})$ per index within a fixed small wave-number disk. Removing the inactive axis costs a bounded sum of order $\sum_{j\ge1}j^{-2}$. Comparing the remaining radial sum to its integral over unit cells gives a bounded error because the gradient decays as $|n|^{-3}$. Extending to the full lattice replaces $\log R$ by $\log L$ with bounded remainder. Their ratio gives Eq.~\eqref{eq:limitVI}. The correction can decay as slowly as $1/\log L$. We never set $b=1$ on a finite lattice.

\begin{figure*}[t]
\centering
\includegraphics[width=.98\textwidth]{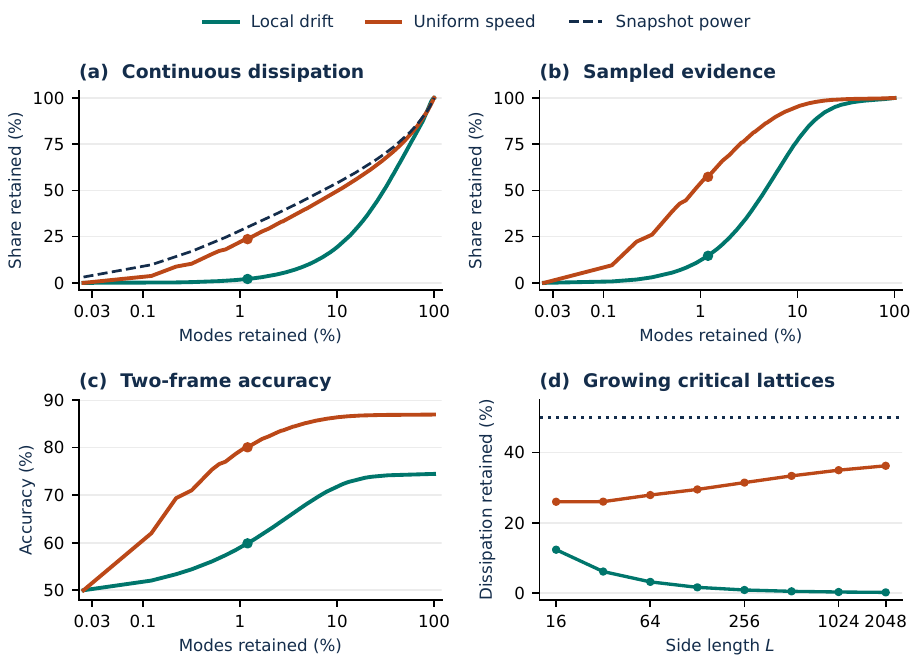}
\caption{\textbf{Which spatial scales reveal the direction of time?}
(a--c) Successively larger disks retain the longest wavelengths first, using the matched fields of Fig.~\ref{fig:mapsVI}. Dots indicate 49 of 4096 real coordinates. Panel (a) includes the common fraction of snapshot power. Panel (b) normalizes by each field's own sampled rate at $h=3$. Panel (c) gives absolute Bayes accuracy. (d) A separate size sequence with $1-b=16/L^2$ and $R=\sqrt{L/\pi}$ retains approximately $L$ coordinates. The dotted line is the uniform-speed limit of $50\%$. All curves use spectral sums or quadrature.}
\label{fig:recoveryVI}
\end{figure*}

\subsection{Which spatial patterns carry directional evidence?}

The retained planes evolve independently of the discarded ones. Consequently Eq.~\eqref{eq:sampleIV} applies separately to each plane, even though an arbitrary partial observation need not be Markovian. For $\nu_k\ne0$ the recorded fraction is
\begin{equation}
 \frac{\sigma_{h,k}}{\sigma_k}=
 \frac{2q_b(k)h}{e^{2q_b(k)h}-1}
 \left(\frac{\sin(\nu_k h)}{\nu_k h}\right)^2.
 \label{eq:filtersVI}
\end{equation}
The first factor measures loss of memory. The second measures ambiguity about the angle turned between photographs. A slow pattern can retain its contrast yet turn through a half revolution, leaving no evidence of which way it turned.

At $h=3$ the matched fields give total sampled rates of $0.28919$ and $0.85560$ nats per unit time for local drift and uniform speed, respectively. The disk $|n|\le4$ captures $29.99\%$ of snapshot power in either field. It captures $2.11\%$ versus $23.66\%$ of continuous dissipation and $14.63\%$ versus $57.34\%$ of the respective sampled rates. Figure~\ref{fig:recoveryVI}(d) also shows why the asymptotic statement requires care. Even at $L=2048$, the uniform-speed share is $36.25\%$, still well below its limit of $50\%$.

\subsection{Entropy production and classification efficiency}

For a retained band $K$, evaluate Eq.~\eqref{eq:accuracyV} using only $k\in K$ and $v_k=2h\sigma_{h,k}$. With all coordinates the optimal accuracies are $74.47\%$ and $86.96\%$, respectively. With only 49 they are $59.86\%$ and $80.06\%$. Thus, at the same continuous dissipation, the long waves of the second field alone permit more accurate decisions than the complete first field. As a check, 8192 independent pairs per drive simulated in real sine and cosine coordinates gave $60.14\%$ and $79.92\%$ for the disk and $74.49\%$ and $86.77\%$ for the full fields.

An even sharper distinction emerges as the lattice grows. For local drift in the critical window above and fixed $h>0$, both factors in Eq.~\eqref{eq:filtersVI} approach one uniformly on the shrinking active disk. A fixed fraction of its $O(R^2)$ coordinates have $v_k$ bounded below by a positive constant. The product in Eq.~\eqref{eq:accuracyV} is therefore bounded by an exponentially decreasing function of $R^2$. Hence
\begin{equation}
 \boxed{F(K_R)\longrightarrow0,\qquad
 p_*(K_R,h)\longrightarrow1.}
 \label{eq:distinctionVI}
\end{equation}
The disk accumulates enough evidence to decide the direction with vanishing error probability, even as its share of total dissipation disappears. For the size sequence in Fig.~\ref{fig:recoveryVI}(d), with $\omega=0.03$ and $h=3$, the local disk accuracy rises from $54.09\%$ at $L=16$ to $97.17\%$ at $L=2048$, while its dissipation share falls from $12.30\%$ to $0.106\%$. Detecting a direction and accounting for the entropy produced are different experimental goals. 
The distinction persists outside the critical window when $\alpha>1/2$. Criticality changes the growth needed for a long-wave decision.

\subsection{What must a learner know?}

What if the camera operator knows that the motion is local but does not know its speed or direction? Let $A_k$ be the signed area (the determinant of the two frame vectors) in one real Fourier plane, oriented so that positive frequency gives positive mean. Count each plane once. Instead of fitting one weight per plane, let each plane vote for a direction in the image:
\[
 U=\sum_k A_k\,(\sin k_x,\sin k_y)^\top .
\]
This choice follows from the exact likelihood. For angular frequency $\nu_k=w_x\sin k_x+w_y\sin k_y$, the coefficient multiplying $A_k$ is $q_b(k)\sin(h\nu_k)/\sinh(hq_b(k))$. On long waves in the critical window it approaches $\nu_k$ in relative terms wherever $\nu_k\ne0$. The two entries of $U$ thus allow a classifier to learn a common drift rather than each wave separately.

\begin{figure*}[t]
\centering
\includegraphics[width=.98\textwidth]{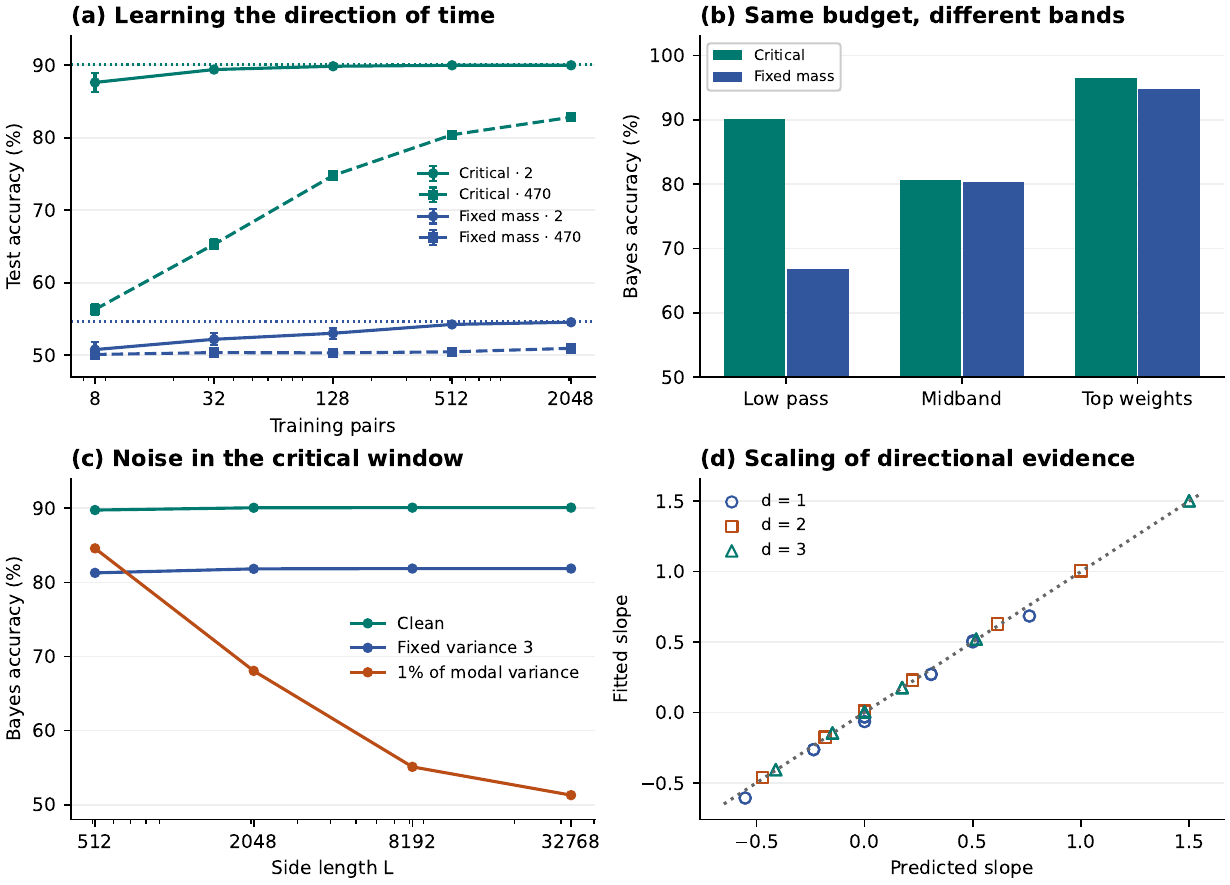}
\caption{\textbf{Which advantages survive realistic constraints?}
(a) Logistic regression with 2 pooled or 470 free coefficients at $L=8192$. Dotted lines give Bayes accuracies and bars show pointwise 95\% intervals for the mean over 40 repeats.
(b) Exact pair accuracy at $L=2048$ for 470 planes selected by radius or by known directional weights. The vertical axis starts at chance.
(c) Independent noise in both frames at criticality, with fixed absolute or relative variance. Panels (a)--(c) allow 941 real coordinates including the mean.
(d) Slopes of $\log V_L$ against $\log L$ for generalized dispersions with nonnegative effective power $s$. Symbols can overlap. See Supplemental Material for the protocol.}
\label{fig:tests}
\end{figure*}

With 32 labeled pairs at criticality, logistic regression on $U$ reached $89.40\%$ accuracy against $65.30\%$ with 470 independent coefficients [Fig.~\ref{fig:tests}(a)]. The Bayes accuracy was $90.09\%$. Both learners saw the same images. The advantage depends on knowing which spatial relationships can share a coefficient. Stronger regularization helped the unrestricted learner at larger sample sizes.

Can one labeled pair calibrate the direction of playback? Correlation detectors have a long history in motion estimation~\cite{potters94}. Centroid classifiers exploit replication across coordinates~\cite{hall10}. In particular, Schmidt \emph{et al.} used the signed training vector as the classifier in a Gaussian location model~\cite{schmidt18}. We apply that rule to a two-dimensional statistic whose entries are sums of dependent products within each independent plane. The question here is which spatial cutoff makes this statistic concentrate. In the critical window a growing disk contains many independent votes, even within one pair of images. Multiply the training vector by its playback label and use the sign of its dot product with the test vector. For any fixed nonzero local drift this rule has vanishing error on growing subextensive disks (Supplemental Material). The number of spatial measurements still grows. The label resolves a sign ambiguity. Without it, reversing the drift and both playback labels leaves the experiment unchanged. With a sign-symmetric drift prior, even an unlimited supply of unlabeled pairs cannot identify the absolute direction of playback. The Supplemental Material gives uniform moment bounds, a quadratic-form concentration estimate~\cite{rv13} and tests of drift mismatch.

\subsection{What changes with the camera?}

The low-pass constraint matters. When any set of complete planes is allowed, keeping the largest $v_k$ minimizes the error because every factor in the error integral decreases with its weight. At fixed mass the accuracy at $L=2048$ jumps from $66.77\%$ for the disk to $94.75\%$ for this oracle selection. At criticality the corresponding values are $90.07\%$ and $96.50\%$ [Fig.~\ref{fig:tests}(b)]. These rankings assume known parameters.

Independent detector noise of fixed variance raises the cost of a target accuracy but preserves the bounded critical budget. Noise proportional in variance to each mode's power changes the exponent back to $1/2$ [Fig.~\ref{fig:tests}(c)]. This distinction arises because the decision depends on the small displacement between two large amplitudes. The scaling checks across three dimensions [Fig.~\ref{fig:tests}(d)] likewise point to the competition between motion and random innovations. Even a perfect camera can miss motion if its sampling clock is synchronized with the field.

\section{When irreversibility becomes invisible}
\label{sec:camera}

\emph{Can a physical system become increasingly irreversible while every observation we make becomes perfectly reversible?} Fix the camera clock. A pattern that makes half a turn between frames ends up in the same position whether it turns clockwise or counterclockwise. Now let it make three half turns instead. In our field this change multiplies the dissipation by nine, yet leaves the probability of every recorded movie unchanged.

\subsection{The role of temporal resolution}

\begin{figure*}[t]
\centering
\includegraphics[width=.88\textwidth]{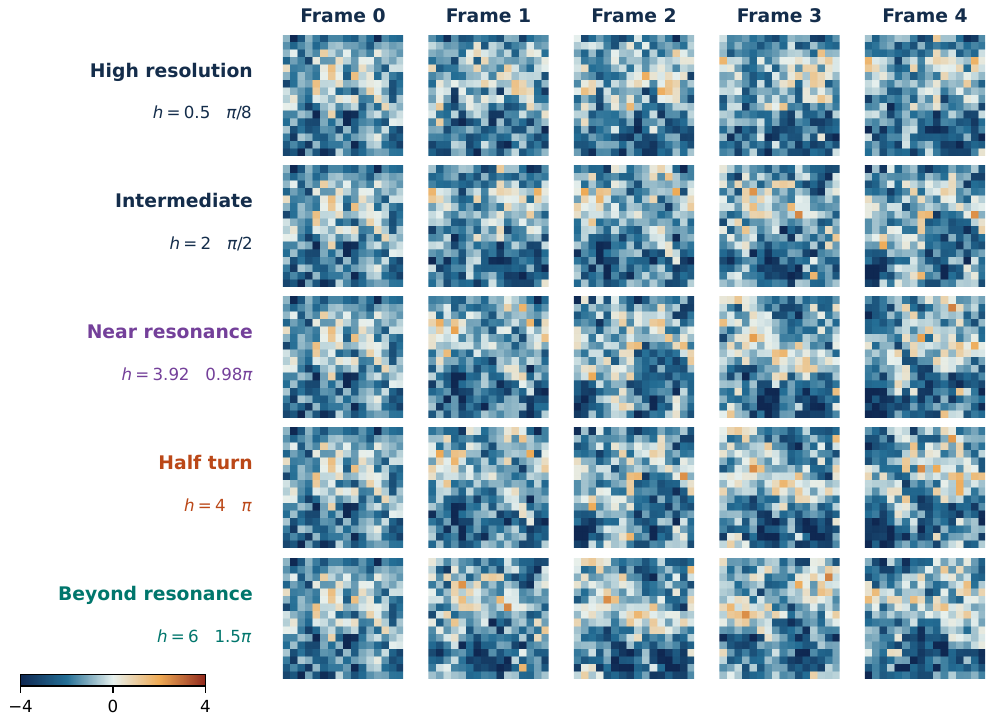}
\caption{\textbf{When the camera erases the arrow of time.}
Five recordings of one stationary $16\times16$ field with $b=0.996$ and $\Omega=\pi/4$. We generated the field at the union of the observation times with exact Gaussian transitions. Labels give the interval $h$ and the angle swept by each active plane. Column $j$ records time $jh$, so the duration varies by row. Pixel values share a fixed color scale. The zero evidence at $h=4$ is a property of the distribution of movies. The images alone do not establish it.}
\label{fig:cameraVII}
\end{figure*}

The low-frequency threshold assumes a fixed nonzero local drive. To see why the mechanism matters, consider the uniform-speed drive of Eq.~\eqref{eq:drivesVI} with $\Omega>0$. Figure~\ref{fig:cameraVII} records one realization on five schedules. Each row begins at the same instant. Compare the third and fourth rows. The pictures look similar, but at the fourth spacing even an arbitrarily long movie cannot tell us which way it runs. Reversibility means that every sequence and its reverse have the same joint density. It does not require an individual movie to look the same frame by frame when reversed.

\subsection{Two competing time scales}

Each rotating plane has a relaxation time $\tau_k=1/q_b(k)$ and a common half-turn time $H=\pi/\Omega$. Choose its orientation so that the rotation is positive. The normalized lagged covariance in its two real coordinates is
\begin{equation}
 e^{-h/\tau_k}
 \begin{pmatrix}
 \cos(\Omega h)&-\sin(\Omega h)\\
 \sin(\Omega h)&\cos(\Omega h)
 \end{pmatrix}.
 \label{eq:planeVII}
\end{equation}
The prefactor measures how much of the initial pattern survives. Only the sine changes sign on reversal. In Fig.~\ref{fig:cameraVII} the slowest active plane has $\tau_k=16.43$. At $H=4$ its normalized diagonal correlation is about $-0.784$. The first photograph still strongly predicts the second, but it predicts it equally well in either direction.

\begin{figure*}[t]
\centering
\includegraphics[width=.99\textwidth]{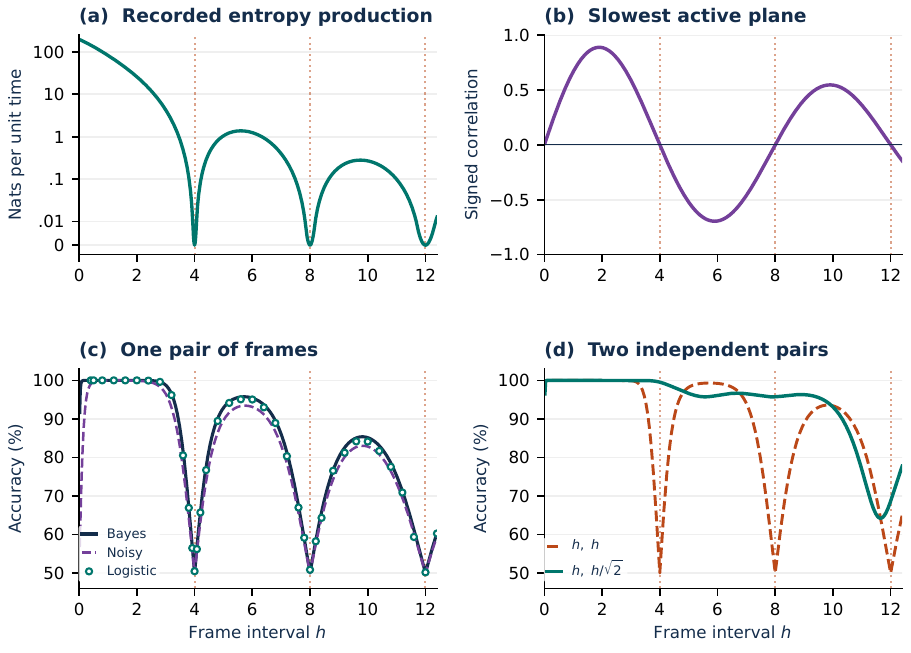}
\caption{\textbf{The visibility of the arrow of time.}
The vertical dotted lines mark half-turn multiples for the field of Fig.~\ref{fig:cameraVII}. (a) Total sampled rate, with a linear scale below $0.01$ and a logarithmic scale above. (b) The lower-left entry of Eq.~\eqref{eq:planeVII} for the slowest active plane. (c) Two-frame Bayes accuracy with and without independent unit-variance pixel noise. Circles show logistic regression on clean pairs. (d) Two independent pairs sharing a playback label, with equal or different intervals. Panel (d) compares equal numbers of frames. The elapsed times differ.}
\label{fig:visibleVII}
\end{figure*}

\subsection{Temporal resonances and sampling-induced reversibility}

Assume a finite lattice with at least one active plane. Summing the sampled rates in Eq.~\eqref{eq:filtersVI} gives
\begin{equation}
 \sigma_h=\frac{2\sin^2(\Omega h)}{h}
 \sum_{k\,{\rm active}}\frac{1}{e^{2q_b(k)h}-1}.
 \label{eq:rateVII}
\end{equation}
The sum counts both real coordinates of each plane and is strictly positive. Thus, for $h>0$,
\begin{equation}
 \boxed{\begin{aligned}
 \Omega h\in\pi\mathbb Z
 &\ \Longleftrightarrow\ C_{\rm asym}(h)=0\\
 &\ \Longleftrightarrow\ \sigma_h=0\\
 &\ \Longleftrightarrow\ p_*(h)=1/2 .
 \end{aligned}}
 \label{eq:resonanceVII}
\end{equation}
At these spacings the sine vanishes at every integer multiple of $h$. By Eq.~\eqref{eq:criterionIV} the entire sampled Gaussian process is reversible. In continuous time $\sigma=\Omega^2\sum_{k\,{\rm active}}1/q_b(k)>0$. For a general collection of frequencies, exact cancellation requires $\nu_k h\in\pi\mathbb Z$ simultaneously for every active mode.

The loss is gradual near a resonance. At fixed lattice size, with $h_n=nH$ and $n\ge1$,
\begin{equation}
 \sigma_{h_n+\delta}=
 \frac{2\Omega^2\delta^2}{h_n}
 \sum_{k\,{\rm active}}\frac{1}{e^{2q_b(k)h_n}-1}
 +O(|\delta|^3).
\end{equation}
The signed correlation crosses zero linearly. The rate vanishes quadratically because evidence for either sense of rotation contributes positively.

\subsection{The paradox of a reversible movie}

At fixed $h$, take $\Omega_m=(2m+1)\pi/h$ for $m=0,1,\ldots$. The transition mean on every active plane is $-e^{-q_b(k)h}$ times its initial value. The innovation covariance is independent of $m$. These processes have identical sampled laws at all movie lengths, while their physical rates grow as $(2m+1)^2$. This is a concrete example of the ambiguity in reconstructing dynamics from discrete observations~\cite{yue,bauer}.

There is an important difference between recognizing the direction of a recording and inferring what could have produced it. For a stationary continuous-time reversible Markov process with ordinary time reversal, the transition operators $P_t$ are self-adjoint in the stationary inner product. For any real square-integrable centered observable $f$,
\begin{equation}
 \mathbb E[f(X_0)f(X_h)]
 =\langle f,P_h f\rangle
 =\|P_{h/2} f\|^2\ge0 .
\end{equation}
This is the semigroup counterpart of a necessary spectral condition for reversible embedding~\cite{jia}. The negative correlation at an odd half turn excludes every such reversible explanation. Within the specified uniform-speed family it gives the sharp lower bound
\begin{equation}
 \sigma\ge(\pi/h)^2\sum_{k\,{\rm active}}1/q_b(k).
\end{equation}
This minimum is conditional on the prescribed diffusion, dispersion and active planes. Reversible observations can already certify hidden dissipation~\cite{skin,rodgers}. Rodgers obtained a minimum over finite-dimensional Ornstein--Uhlenbeck sources for a continuous scalar spectral family and a separate finite-lag bound for bounded instantaneous readouts~\cite{rodgers}. For one continuously observed coordinate of a rotating plane his spectral minimum equals the entire plane rate (Supplemental Material). The raw Gaussian amplitudes here are unbounded. Our minimum instead ranges over angular aliases of a specified sampled field. The nonnegative autocorrelation condition is a standard semigroup obstruction. The smallest half turn attains it. At an even half turn the zero-drive process gives the same sampled law. The sign test relies on ordinary detailed balance of the full continuous Markov dynamics. Equilibrium systems with time-odd momenta can have negative position correlations.

\subsection{When perfect classification becomes impossible}

For any finite number of frames at positive spacing, both playback directions have everywhere positive Gaussian densities. Even away from resonance, exact certainty is therefore unavailable. Away from the zeros, however, the mean log odds per transition is $h\sigma_h>0$. Ergodicity of the stable sampled field makes the optimal error tend to zero with movie length. At a resonance the likelihood ratio is one for every movie. With a fair prior no decision rule can beat chance, regardless of training data or recording duration.

Figure~\ref{fig:visibleVII}(c) repeats the seven-offset logistic experiment at 38 spacings, with 2048 independent training pairs and 8192 independent test pairs per spacing. At $h=3.92,4,4.08$ the population Bayes accuracies are $56.90\%,50\%,56.66\%$. At $h=6$ the optimum returns to $95.42\%$. The learned rule gives $56.47\%,50.46\%,56.20\%$ and $95.03\%$, respectively. We refit at each interval because even the sign of the directional correlation changes across a resonance.

\subsection{Recovering the arrow of time with multiple frame rates}

A second clock can remove the common blind spots. If a nonzero $\Omega$ is invisible at both $h_1$ and $h_2$, then $h_1/h_2$ is a ratio of integers. Thus an irrational ratio excludes exact simultaneous resonances in the ideal model. If $h_1/h_2=p/q$ in lowest terms, write $h_1=p\Delta$ and $h_2=q\Delta$. The common blind frequencies are exactly the nonzero integer multiples of $\pi/\Delta$ in magnitude.

We compare two independent experiments with a shared unknown playback direction. The joint score is the sum of their log odds. Equation~\eqref{eq:accuracyV} applies with the two lists of spectral weights concatenated. At $h=4$, repeating the same interval yields $50\%$ accuracy. Replacing the second interval by $h/\sqrt2$ gives $99.53\%$. All the evidence then comes from the second pair. At $h=6$ the repeated interval instead wins, $99.22\%$ versus $96.10\%$. Multiple rates hedge against unknown resonances. They do not guarantee a better decision at every frequency. For two schedules on the same trajectory the pairs can be dependent and require their joint covariance.

\subsection{Experimental limitations and measurement noise}

Suppose each measured pixel has independent centered Gaussian error of variance $\eta^2$, independent across frames and of the field. The lagged covariance for distinct frames is unchanged, but the measured variance of a mode grows from $1/q_b(k)$ to $1/q_b(k)+\eta^2$. Replacing the normalized correlation by $e^{-q_b(k)h}/(1+\eta^2 q_b(k))$ gives the two-frame weights
\begin{equation}
 v_k^{(\eta)}=
 \frac{4\sin^2(\nu_k h)}
 {e^{2q_b(k)h}(1+\eta^2 q_b(k))^2-1}.
\end{equation}
At $h=6$, unit noise variance reduces optimal accuracy from $95.42\%$ to $93.11\%$. Noise preserves the exact zeros. The noisy movie generally has memory, so the two-frame divergence divided by $h$ need not equal its full path rate~\cite{ghosal}.

Real clocks have finite precision. Even ideal incommensurate intervals admit near coincidences. Long intervals can also erase memory at both rates. A practical test should record time stamps, vary the interval around a suspected zero, and look for a sign change in the cross-correlation while the diagonal correlation remains appreciable. Such a measurement distinguishes synchronization from simple loss of memory in this model.

\section{Discussion and conclusions}
\label{sec:discussion}

The camera in Fig.~\ref{fig:budget} keeps the same 941 numbers from each of two images. On the largest lattice it succeeds about nine times in ten in the critical window and barely more than half the time at fixed mass. Why should moving closer to criticality change what the camera can see?

\subsection{What criticality buys the observer}

A long wave in our locally driven field turns through only a small angle between frames. Away from criticality, random innovations overwhelm that small displacement as its wavelength grows. Near the stability boundary the wave has a larger typical amplitude. A smaller angle applied to a larger radius can produce a detectable displacement. The number of useful witnesses then grows with the number of long waves observed. This is why a bounded budget can meet a fixed accuracy target, while error approaching zero still demands increasing the budget. The precise threshold depends on the dispersion and the drive. The Supplemental Material gives conditions for other Gaussian fields.

\subsection{Where does the arrow of time hide?}

In a stationary Gaussian field, the evidence lies in which fluctuation tends to precede which other fluctuation. Either observer in Fig.~\ref{fig:neighbors} can watch a single pixel indefinitely and see a reversible process. Together they can ask whether a brightening on the left predicts a brightening on the right better than the reverse. The difference survives averaging even when the two pixels have identical brightness distributions.

For jointly Gaussian variables that are even under time reversal, these comparisons exhaust the available tests of reversibility in the population, provided we include every pair of coordinates and every lag. A single asymmetric cross-covariance suffices to establish a direction. To rule one out requires symmetry at all lags. The signed areas of Sec.~\ref{sec:visibility} turn this distinction into a measurement. For the commuting dynamics studied here, the optimal classifier combines those areas with weights determined by the spatial couplings and the camera interval.

\subsection{Entropy, spatial organization and irreversibility}

A snapshot tells us how often a configuration occurs. To measure a current, we must also know how probability moves through that configuration. The two rows of Fig.~\ref{fig:mapsVI} share the entire stationary distribution, including its entropy and spatial correlations. We even matched the total continuous entropy production. Yet with 49 long-wavelength coordinates the uniform-speed field permits $80.06\%$ accuracy, exceeding the $74.47\%$ available from all 4096 coordinates of the locally driven field at the same frame spacing.

The difference has a physical origin. Near criticality the broadest patterns persist longest. The local drive also turns them more slowly, offsetting the increase in their lifetime. The nonlocal drive maintains the angular speed of every active plane. This comparison singles out the long-wavelength behavior of the driving mechanism as a condition for concentrating dissipation in slow fluctuations. A static power spectrum alone cannot establish that condition.

\subsection{Why detecting irreversibility is different from measuring dissipation}

How much information does it take to recognize the direction of a movie? Imagine that the person operating the projector records the outcome of a fair coin toss on a slip of paper. The viewer needs to recover one bit. Measuring dissipation asks how rapidly the log evidence accumulates, even after the viewer is already confident about the answer.

More precisely, let $D$ be the fair playback label, $Y$ the recording and $e_*=1-p_*$ the optimal error probability. The binary form of Fano's inequality~\cite{cover} gives
\begin{equation}
 1-H_2(e_*)\le I(D;Y)\le 1\quad\text{(bits)},
 \label{eq:bitVIII}
\end{equation}
where $H_2$ is binary entropy with base-two logarithms. Equivalently $I(D;Y)$ is the Jensen--Shannon divergence of the two observed laws in bits~\cite{feng}. The lower bound follows because the optimal guess and a single indicator of whether it was wrong determine $D$. In contrast, the mean forward log likelihood ratio in Eq.~\eqref{eq:oddsV} is a relative entropy measured in nats and has no one-bit ceiling.

For the local drive at $L=2048$ in Sec.~\ref{sec:spectrum}, the two retained images of the low-frequency band give $97.17\%$ optimal accuracy by quadrature. They carry at least $0.814$ bit about the coin toss, although the band accounts for only $0.106\%$ of continuous dissipation. In the limit of Eq.~\eqref{eq:distinctionVI}, the viewer recovers the full bit. The number of observed modes grows, as does their absolute evidence. Their share of the total vanishes because the rest of the field contributes still more. This distinction matters whenever a successful classifier is used to make claims about how much dissipation has been measured.

\subsection{What a reversible movie can tell us about an irreversible world}

At a half turn the opposite extreme occurs. In Fig.~\ref{fig:cameraVII} the direction label is independent of the entire sampled movie. Recording more frames at the same spacing cannot recover even a fraction of the bit. Nevertheless, an active coordinate at an odd half turn has negative lagged autocorrelation. This statistic survives playback reversal. It can therefore exclude a class of physical mechanisms without identifying which end of the movie came first.

Time-symmetric evidence for hidden dissipation has precedents in coarse-grained networks~\cite{skin}. Here even the signed autocorrelation of a single measured mode supplies a test. The exclusion applies to stationary continuous-time Markov dynamics satisfying ordinary detailed balance, for which the autocorrelation of a real observable cannot be negative. A positive lower bound on the dissipation in Sec.~\ref{sec:camera} uses the additional uniform-speed model. At an even half turn the same sampled field admits a zero-drive explanation. Thus even among perfectly reversible movies, some constrain the underlying dynamics more strongly than others.

\subsection{The role of observation and experimental design}
A training example can itself contain many independent measurements. In our local Gaussian model the individual waves vote on the same drift. This spatial replication explains how a learner can need just one labeled pair while still requiring a growing number of coordinates. The argument would fail if the training and test images had unrelated drift directions.

Suppose a time-reversal classifier performs at chance. A useful next measurement is the ordinary autocorrelation of the same modes. If it remains appreciable, record at intervals slightly shorter and longer than the suspected resonance. In the model of Fig.~\ref{fig:visibleVII}, the signed correlation changes sign while the sampled rate rises quadratically on both sides. If the memory has already decayed, shorten the interval first.

The calculations assume instantaneous exposures, a known drive family and fixed time stamps. A second sampling rate can provide a check against synchronization. At $h=4$, repeating the blind interval leaves the accuracy at $50\%$, whereas using $4/\sqrt{2}$ for the second independent pair raises it to $99.53\%$. The second pair supplies all the evidence in this example. For a fixed recording duration, a sufficiently fast acquisition also allows several coarser schedules to be tested afterward. Their estimates share frames and must be treated as dependent. In learning experiments, whole recordings should be assigned to training or test sets before generating clips or reversed copies.

\subsection{Implications for complex physical and biological systems}

Two experimental examples illustrate what could be tested. Argun \emph{et al.} measured gyration and heat flow in an optically trapped colloidal particle coupled to two heat baths~\cite{argunVIII}. A comparison of the two-coordinate circulation at several frame spacings with the independently characterized heat flow could separate the effect of observation from a change in the driving conditions.

In living systems, Battle \emph{et al.} examined probability fluxes in a plane spanned by the angle and curvature of a primary cilium~\cite{battle}. One could ask how much of the directional signal in those two measurements survives temporal subsampling, and whether the answer changes when the two variables are analyzed separately. These experiments motivate tests of the framework. Neither requires the biological or colloidal system to share the exact common-frequency resonance of our lattice.

\subsection{Limitations and open questions}

The Gaussian assumption makes the covariance criterion complete. Beyond Gaussianity, a movie can have symmetric two-point correlations and still reveal its direction through higher-order statistics. Hidden variables and detector noise can introduce memory, making the evidence in successive pairs nonadditive. Variables such as momenta change sign under physical time reversal. In their presence an equilibrium process can exhibit negative position correlations.

The exponent formulas describe independent Gaussian planes with specified infrared power laws, angular coverage and fixed lag. In particular, the one-label result uses the two-dimensional local model. The generalized dispersion tests concern the known-drift decision. For nonlinear interacting fields even matching two-point spectra need not fix the likelihood or the variance of the pooled vote. Extending either threshold would require control over correlations between planes and over higher moments. A common blind interval requires commensurate frequencies. A spread of frequencies may leave a minimum with residual evidence. The interpretation of a path likelihood ratio as physical entropy production also requires the appropriate reversal and a thermodynamically consistent model of the environment~\cite{seifert,dc}. For a phenomenological movie alone we can quantify statistical distinguishability.

Two open questions follow. How large a spread of rotation frequencies can an experiment tolerate before a resonance becomes indistinguishable from ordinary relaxation? In an interacting field with dependent modes, can a vanishing fraction of dissipation still supply essentially the entire playback bit? Both questions require controlling finite recording time as well as spatial resolution.

\subsection{Concluding remarks}

Return one last time to the camera. Keeping every fourth frame of the traveling pattern in Fig.~\ref{fig:movies} removes the evidence that it traveled to the right. Restoring an intermediate frame lets us compare how well the same patch predicts a fluctuation to its right and to its left. What the camera missed was the order in which those places brightened.

A movie played backward may look perfectly natural even when the physical system that produced it continuously dissipates energy. Conversely, a small collection of fluctuations may reveal the direction of time while accounting for almost none of that dissipation. In a Gaussian random field the arrow of time is encoded in the relationships between fluctuations. Criticality changes how many of those relationships we need to observe. The rhythm of observation can still conceal them all.

\section*{Computational methods}
Population probabilities were computed by quadrature. Synthetic tests used independent Gaussian draws. OpenAI ChatGPT and Codex assisted with analysis, programming, execution of numerical checks and figure preparation. %The Supplemental Material specifies simulation designs, independent covariance checks and uncertainty estimates.
\section*{Data Availability}
The reproducibility package can be found at: \url{https://github.com/alexandrelevada/Arrow_of_Time_Gaussian_Fields}.
% DRAFT ONLY. Replace bracketed text after review by the author.
%\section*{Conflicts of Interest}
%The authros declare no conflict of interest.
\section*{AI Use Disclosure}
OpenAI ChatGPT and Codex assisted with literature synthesis, numerical experiments, figures and manuscript revisions. %The author specified the physical questions and requested tests of critical scaling, noise, training and spectral selection. [Describe the checks actually completed by the author before submission.]

\bibliography{references}
\end{document}